\documentclass[aps,prx,twocolumn,superscriptaddress,nofootinbib]{revtex4-2}
\usepackage{bm}
\usepackage[T1]{fontenc}
\usepackage{amsmath,amssymb,mathtools,dsfont,physics}
\usepackage{braket}
\usepackage{graphicx}
\usepackage{hyperref}
\usepackage[capitalize]{cleveref}
\usepackage{amsthm}
\usepackage{bbm}
\usepackage[version=4]{mhchem}
\usepackage{makecell}

\newtheorem{proposition}{Proposition}
\newtheorem{lemma}{Lemma}

\usepackage{xcolor}

\DeclareMathOperator{\sgn}{sgn}

\begin{document}

\title{Cost-Optimal Interpolation Between Biased and Unbiased Hamiltonian Simulation}

\author{Yuto Morohoshi}
\email{u542400c@ecs.osaka-u.ac.jp}
\affiliation{Graduate School of Engineering Science, The University of Osaka, 1-3 Machikaneyama, Toyonaka, Osaka, 560-8531, Japan}

\author{Kosuke Mitarai}
\email{mitarai.kosuke.es@osaka-u.ac.jp}
\affiliation{Graduate School of Engineering Science, The University of Osaka, 1-3 Machikaneyama, Toyonaka, Osaka, 560-8531, Japan}
\affiliation{Center for Quantum Information and Quantum Biology, The University of Osaka, 1-2 Machikaneyama, Toyonaka, Osaka, 560-0043, Japan}

\author{Chusei Kiumi}
\email{c.kiumi.qiqb@osaka-u.ac.jp}
\affiliation{Center for Quantum Information and Quantum Biology, The University of Osaka, 1-2 Machikaneyama, Toyonaka, Osaka, 560-0043, Japan}

\date{\today}

\begin{abstract}
    Randomized product-formula algorithms offer advantages over their deterministic counterparts and are expected to play a key role in achieving the first practical quantum advantage in the early fault-tolerant era.
    Among them, qDRIFT trades bias against gate count, whereas Time Evolution by Probabilistic Angle Interpolation (TE-PAI) is unbiased but trades gate count against sampling overhead.
    In this work, we propose Generalized TE-PAI, a framework that unifies these ideas and allows the trade-off among bias, gate count, and sampling overhead to be tuned to a prescribed accuracy.
    Generalized TE-PAI continuously interpolates between TE-PAI and its biased variant (Biased TE-PAI), which is the counterpart of qDRIFT within the framework.
    Like TE-PAI, Generalized TE-PAI retains a finite expected gate count in the limit of infinitely many Trotter steps; in this limit, its error bound depends on the interpolation parameters only through a weighted $\ell_1$-norm of the Hamiltonian coefficients.
    Under suitable approximations, we analytically minimize the total cost under a prescribed error budget.
    We find that for small error budgets, an intermediate interpolation between TE-PAI and Biased TE-PAI achieves a lower cost than either method alone.
    Numerical simulations further demonstrate cost advantages at the same actual MSE across multiple Hamiltonian instances, input states, and observables.
    Our framework provides a systematic way to allocate a prescribed error budget between bias and statistical fluctuations, offering flexibility in meeting problem-specific accuracy requirements.
\end{abstract}

\maketitle
\section{Introduction}

Hamiltonian simulation is one of the most promising applications of quantum computing and serves as a fundamental building block of many quantum algorithms.
As the system size increases, the dimension of the associated Hilbert space grows exponentially, which can make classical simulation computationally intractable.
By contrast, quantum computers can simulate a broad class of Hamiltonian dynamics using polynomial resources~\cite{feynman1982simulating, lloyd1996universal}.
Hamiltonian simulation has applications in a broad range of disciplines, including quantum chemistry~\cite{su2021fault, mcardle2020quantum, cao2019quantum}, condensed matter physics~\cite{childs2018toward, hofstetter2018quantum}, and quantum field theory~\cite{jordan2012quantum, shaw2020quantum}.

Although various approaches have been developed, including methods based on truncated Taylor-series expansions~\cite{berry2015simulating} and quantum signal processing~\cite{low2017optimal, low2019hamiltonian}, product-formula (PF) methods (also referred to as Trotterization)~\cite{childs2021theory, childs2019nearly} are particularly appealing due to their conceptual and practical simplicity.
PF methods are attractive not only because they are straightforward to implement, but also because they can achieve high performance.
Indeed, in practically relevant regimes such as spin dynamics, product formulas are competitive in gate complexity with other quantum-simulation techniques~\cite{childs2018toward, yoshioka2024hunting}.

Recently, many stochastic variants of PF methods have been proposed~\cite{campbell2019random, chen2021concentration, childs2019faster, granet2024hamiltonian, kiss2023importance, berry2020time, cao2025unifying}.
A prominent example is qDRIFT~\cite{campbell2019random}, which trades the gate count against bias, that is, the approximation error of the averaged channel.
With $r$ steps it uses exactly $r$ gates, independent of the number of terms, while its bias scales as $\mathcal{O}(\|\bm{c}\|_1^2T^2/r)$, where $\|\bm{c}\|_1$ denotes the $\ell_1$-norm of the Hamiltonian coefficients and $T$ the simulation time. Subsequent works have refined its sampling strategy~\cite{kiss2023importance, mohammadipour2026mlmc}, extended it to time-dependent Hamiltonians~\cite{berry2020time, cao2025unifying}, and sharpened its error analysis~\cite{chen2021concentration}.

\begin{figure}[t]
    \centering
    \includegraphics[width=\linewidth]{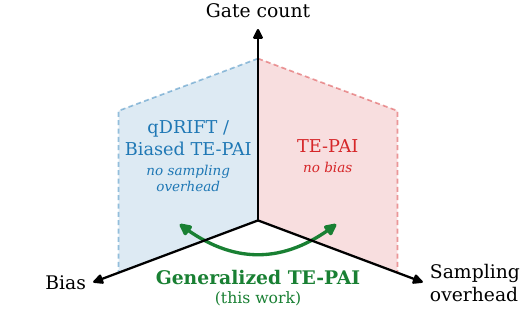}
    \caption{Conceptual illustration of the trade-off among gate count, bias, and sampling overhead. qDRIFT and Biased TE-PAI have no sampling overhead and therefore lie in the plane spanned by bias and gate count (blue). TE-PAI is unbiased and therefore lies in the plane spanned by sampling overhead and gate count (red). Generalized TE-PAI (green arrow) continuously interpolates between Biased TE-PAI and TE-PAI.}
    \label{fig:concept}
\end{figure}

While most stochastic PF methods, including qDRIFT, directly approximate the target evolution channel by sampling random unitaries, some instead estimate only expectation values of observables~\cite{kiumi2025te, granet2024hamiltonian}.
\emph{Time Evolution by Probabilistic Angle Interpolation (TE-PAI)}~\cite{kiumi2025te} is one such expectation-based method, which is unbiased in that its estimator matches the exact expectation value on average. In contrast to qDRIFT, TE-PAI trades gate count against sampling overhead. TE-PAI replaces each Pauli rotation in the first-order PF by either the identity, a rotation by a fixed angle $\pm\Delta$, or a $\pi$ rotation, sampled according to the quasiprobability decomposition of PAI~\cite{koczor2024probabilistic}. In the limit of infinitely many Trotter steps, the discretization error vanishes, while the expected gate count converges to $\mathcal{O}(\|\bm{c}\|_1 T/\Delta)$. The price is a sampling overhead of $\exp[\mathcal{O}(\|\bm{c}\|_1 T\Delta)]$. Thus, the angle $\Delta$ controls this trade-off.

qDRIFT and TE-PAI thus occupy two extremes, as illustrated in FIG.~\ref{fig:concept}: the former accepts bias to avoid any sampling overhead, whereas the latter accepts sampling overhead to remain unbiased.
In practice, however, the goal is often to meet a target accuracy at minimum total cost, and neither extreme should be optimal in general. To the best of our knowledge, no existing method allows this trade-off to be chosen systematically for a given accuracy requirement. In this work, we propose \emph{Generalized TE-PAI}, which meets this goal by continuously interpolating between these two extremes.

To this end, we interpolate between TE-PAI and a biased variant of TE-PAI (Biased TE-PAI) introduced by Hasselgren and Koczor~\cite{hasselgren2026quantum}, which closely resembles qDRIFT, exhibiting the same trade-off between bias and gate count. Biased TE-PAI removes the $\pi$ rotations from TE-PAI, thereby eliminating the sampling overhead at the cost of an approximation bias; it was introduced in the context of matrix-product-state (MPS) based classical simulation. A similar trade-off between bias and sampling overhead was considered for the synthesis of a single quantum operation in Ref.~\cite{koczor2024sparse}; our work extends this trade-off to Hamiltonian simulation by applying it to the constituent Pauli rotations and analyzing its effect on the total cost.

TE-PAI and Biased TE-PAI share two key features, which make it straightforward to interpolate between them. 
First, at a fixed rotation angle $\Delta$, TE-PAI and Biased TE-PAI retain a finite expected gate count in the infinite-Trotter-step limit, whereas standard qDRIFT requires infinitely many gates.
Generalized TE-PAI inherits this property; taking this limit eliminates the discretization error and simplifies the error analysis, leaving only the statistical fluctuations and the approximation bias introduced by Biased TE-PAI.
This bias is controlled by the tunable rotation angle $\Delta$, rather than by the number of steps $r$ as in qDRIFT.
Second, both methods use only constant-angle $\Delta$ and $\pi$ rotations (Biased TE-PAI uses only the former), where the $\Delta$ rotations are non-Clifford gates and the $\pi$ rotations are Pauli operators.
Generalized TE-PAI also inherits this property and thus requires only a single type of non-Clifford gate, which is particularly advantageous in the fault-tolerant quantum computing (FTQC) era \cite{kiumi2025te}.

Our technical contributions are threefold: 
1) We derive an upper bound on the mean squared error (MSE) of the expectation-value estimator of Generalized TE-PAI and demonstrate that tuning its parameters enables control over the trade-off between bias and sampling overhead.
2) We formulate a cost-minimization problem that is independent of the initial state and observable under a prescribed error budget and solve it analytically. As a result, we find that for small error, an intermediate interpolation achieves a lower cost than both TE-PAI and Biased TE-PAI.
3) Numerical simulations of a ten-qubit spin model demonstrate improvements in actual MSE across 20 coefficient seeds, two input states, and three observables.
To our knowledge, TE-PAI and Biased TE-PAI are the only prior Hamiltonian simulation methods that use fixed-angle interpolation of Pauli rotations without ancillary qubits.
Generalized TE-PAI preserves this FTQC-friendly circuit structure and can achieve a given MSE at a lower total cost than either method.

The remainder of this paper is organized as follows.
We begin by describing the setup considered in Section~\ref{sec:setup}, followed by detailed descriptions of Exact and Biased TE-PAI in Section~\ref{sec:prior_methods}.
In Section~\ref{sec:gen_tepai}, we introduce Generalized TE-PAI, analyze its gate count and error, and demonstrate its ability to trade off bias and variance by tuning its parameters.
In Section~\ref{sec:cost_min}, we formulate a cost-minimization problem within the Generalized TE-PAI framework and derive its analytical solution.
In Section~\ref{sec:numerical_experiment}, we numerically demonstrate the effectiveness of Generalized TE-PAI.
Finally, we conclude the paper and discuss future research directions in Section~\ref{sec:conclusion}.

\section{Setup}\label{sec:setup}
Throughout this paper, we consider simulating $U(T)=e^{-iHT}$ for a total simulation time $T$.
We consider a time-independent $n$-qubit Hamiltonian
\begin{align}
    H=\sum_{i=1}^L c_i P_i,
\end{align}
where $L$ is the number of terms, each $P_i \in \{I,X,Y,Z\}^{\otimes n}\setminus \{I^{\otimes n}\}$ is an $n$-qubit Pauli string, and $c_i \in \mathbb{R}$ is a real coefficient.
We use calligraphic letters to denote the channels associated with unitary operators, as in $\mathcal{U}(T)[\rho] = U(T)\rho U(T)^{\dagger}$.
Our goal is to estimate the ideal expectation value $o_{\mathrm{ideal}}\coloneqq \Tr[O\mathcal{U}(T)[\rho]]$ for an arbitrary input state $\rho$ and observable $O$ with $\|O\|\le1$.

The first-order PF approximates the exact evolution $U(T)$ by a product of Pauli rotations~\cite{lloyd1996universal}:
\begin{align}\label{eq:first_pf}
    U(T) = S(\tau)^r+\mathcal{O}(r\tau^2), \quad S(\tau) \coloneq \prod_{i=1}^L R_{P_i}(2c_i\tau),
\end{align}
\footnote{
Products are ordered so that the factor with the smallest index acts first: $\prod_{i=1}^{L} A_i\coloneqq A_L\circ\cdots\circ A_1$.
}
where $\tau\coloneqq T/r$ denotes the time step and $r$ the number of Trotter steps.
Here, $R_P(\theta)\coloneq e^{-i\theta P/2}$ is a Pauli rotation, where each angle is set to $\theta_i=2c_i\tau$.
The term $\mathcal{O}(r\tau^2)$ denotes the discretization error, also known as the Trotter error.
This discretization error is a source of bias and can be eliminated in the limit $r\to\infty$, which requires infinitely many gates in the first-order PF.

When estimating observables through Hamiltonian simulation, errors generally arise from two sources: systematic bias and statistical variance.
We denote by $\hat{o}$ a single-shot estimator based on the $r$-step first-order PF.
We define its bias and variance as $\operatorname{Bias}[\hat{o}]=\mathbb{E}[\hat{o}]-o_{\mathrm{ideal}}$ and $\operatorname{Var}[\hat{o}]=\mathbb{E}[\hat{o}^2]-\mathbb{E}[\hat{o}]^2$, respectively.
The mean squared error (MSE) is widely used as a unified metric that accounts for both bias and variance.
We estimate $o_{\mathrm{ideal}}$ by averaging $M$ independent samples $\hat{o}^{(1)},\ldots,\hat{o}^{(M)}$ of $\hat{o}$ and define the MSE of this average as
\begin{equation}
\begin{aligned}
    \operatorname{MSE}
    &\coloneqq\mathbb{E}\!\left[
        \left(\frac{1}{M}\sum_{m=1}^{M}\hat{o}^{(m)}
        -o_{\mathrm{ideal}}\right)^2
    \right]\\
    &=\operatorname{Bias}[\hat{o}]^2
        +\frac{\operatorname{Var}[\hat{o}]}{M}.
\end{aligned}
\end{equation}
We write $\operatorname{MSE}_r$ when making the dependence on a finite number of Trotter steps explicit.

\begin{table*}[t]
    \caption{\label{tab:comparison}
    Comparison of Exact, Biased, and Generalized TE-PAI.
    All values are obtained in the limit of infinitely many Trotter steps, $r\to\infty$.
    See Appendix~\ref{sec:mse_gen_tepai} for the derivation.
    $T$ denotes the simulation time, $\|\bm{c}\|_1=\sum_{i=1}^L|c_i|$ the $\ell_1$-norm of the Hamiltonian coefficients, and $\Delta$ the rotation angle.
    In Generalized TE-PAI, the upper bound on the magnitude of the bias and the sampling overhead depend on the interpolation parameters $\lambda_i$ only through the weighted $\ell_1$-norm $V=\sum_{i=1}^L \lambda_i |c_i|$.
    Exact and Biased TE-PAI are recovered as special cases of Generalized TE-PAI by setting all interpolation parameters to $\lambda_i=1$ or $\lambda_i=0$, respectively.
    }
    \begin{ruledtabular}
    \begin{tabular}{cccc}
         & Exact ($V=\|\bm{c}\|_1$)\cite{kiumi2025te}
         & Biased ($V=0$)\cite{hasselgren2026quantum}
         & Generalized ($0\le V \le \|\bm{c}\|_1$) (our work) \\
        \hline
        \makecell{Upper bound on \\ the magnitude of the bias}
        & 0
        & $\Delta\|\bm{c}\|_1T$
        & $\Delta(\|\bm{c}\|_1-V)T$ \\
        Sampling overhead
        & $\exp\left(4\|\bm{c}\|_1T\tan\frac{\Delta}{2}\right)$
        & 1
        & $\exp\left(4VT\tan\frac{\Delta}{2}\right)$ \\
    \end{tabular}
    \end{ruledtabular}
\end{table*}

\section{Prior Methods}\label{sec:prior_methods}
This section reviews two existing methods, \emph{Exact TE-PAI}~\cite{kiumi2025te} and \emph{Biased TE-PAI}~\cite{hasselgren2026quantum}.
To distinguish the two methods, we hereafter refer to the method introduced in Ref.~\cite{kiumi2025te} as Exact TE-PAI.
In both methods, each Pauli rotation channel $\mathcal{R}_{P_i}(\theta_i)$ is replaced by a stochastic combination of other rotation channels, with Exact and Biased TE-PAI using quasiprobability sampling and ordinary probabilistic sampling, respectively.

\subsection{Exact TE-PAI}
Exact TE-PAI is a Hamiltonian simulation method based on quasiprobability sampling.
For a general description of quasiprobability sampling, see Appendix~\ref{sec:qpd}.
Specifically, Exact TE-PAI uses Probabilistic Angle Interpolation (PAI)~\cite{koczor2024probabilistic}.
An arbitrary Pauli rotation channel $\mathcal{R}_P(\theta)$ with $|\theta|\le \Delta\le \pi/2$ can be decomposed exactly into a linear combination of rotation channels with angles $0$, $\sgn(\theta)\Delta$, and $\pi$.
We refer to this decomposition as \emph{Exact PAI}:
\begin{align} \label{eq:exact_pai}
    \mathcal{R}_P(\theta) = \gamma_1(|\theta|)\mathbbm{1} + \gamma_2(|\theta|)\mathcal{R}_P(\sgn(\theta)\Delta) + \gamma_3(|\theta|)\mathcal{R}_P(\pi)
\end{align}
with
\begin{equation}
\begin{aligned}
    & \gamma_1(|\theta|)=\csc \left(\frac{\Delta}{2}\right) \cos \left(\frac{|\theta|}{2}\right) \sin \left(\frac{\Delta}{2}-\frac{|\theta|}{2}\right), \\
    & \gamma_2(|\theta|)=\csc (\Delta) \sin (|\theta|), \\
    & \gamma_3(|\theta|)=-\sec \left(\frac{\Delta}{2}\right) \sin \left(\frac{|\theta|}{2}\right) \sin \left(\frac{\Delta}{2}-\frac{|\theta|}{2}\right).
\end{aligned}
\end{equation}

Exact TE-PAI applies Exact PAI decomposition~\eqref{eq:exact_pai} to the first-order PF given in Eq.~\eqref{eq:first_pf} to estimate $o_{\mathrm{ideal}}$.
In Exact TE-PAI, the probability of sampling $\mathbbm{1}$ is $|\gamma_1(|\theta_i|)|/\|\bm{\gamma}(|\theta_i|)\|_1=1+\mathcal{O}(\tau)$, which implies that the expected gate count converges to a constant in the limit $r\to\infty$.
This property enables Exact TE-PAI to construct an unbiased estimator that is free from discretization error while requiring only a finite expected number of gates, in contrast to the first-order PF.

The price is an increase in the required number of measurements.
In Exact TE-PAI, each measurement outcome is multiplied by a factor whose magnitude is $G_r^{(\mathrm{EX})}=\prod_{i=1}^{L}\left(\|\bm{\gamma}(|\theta_i|)\|_1\right)^r$.
Hoeffding's inequality then implies that the number of measurements required to achieve a statistical error $\varepsilon_{\text{stat}}$ scales as $\mathcal{O}(G_r^{(\text{EX})2}/\varepsilon_{\text{stat}}^2)$.
Thus, a larger value of $G_r^{(\text{EX})}$ leads to a larger number of required measurements.
We therefore refer to $G_r^{(\text{EX})2}$ as the \emph{sampling overhead} of Exact TE-PAI.

Notably, although a larger sampling overhead increases the required number of measurements, the sampling overhead converges in the limit $r\to\infty$ as
    \begin{align}
        \lim_{r\to\infty}G_r^{(\text{EX})2}=\exp\left( 4\|\bm{c}\|_1T\tan\frac{\Delta}{2} \right).
    \end{align}
Thus, the required number of measurements also remains finite in this limit.
Generalized TE-PAI inherits this convergence, allowing the same limit to be taken.

\subsection{Biased TE-PAI}
The negativity of the coefficient $\gamma_3$ in Exact TE-PAI leads to a sampling overhead.
To address this issue, Biased TE-PAI eliminates the $\pi$ rotation~\cite{hasselgren2026quantum}:
\begin{align}\label{eq:biased_tepai}
    \mathcal{S}^{(\mathrm{BI})}\left( \tau \right) &= \prod_{i=1}^L \mathcal{R}_{P_i}^{(\mathrm{BI})}(\theta_i),
\end{align}
where
\begin{align}\label{eq:biased_pai}
    \mathcal{R}_{P_i}^{(\mathrm{BI})}(\theta_i) &\coloneqq \left(1-\frac{|\theta_i|}{\Delta}\right)\mathbbm{1} + \frac{|\theta_i|}{\Delta} \mathcal{R}_{P_i}(\sgn(\theta_i)\Delta).
\end{align}
We refer to the decomposition of Eq.~\eqref{eq:biased_pai} as \emph{Biased PAI}.
Like Exact TE-PAI, Biased TE-PAI applies the biased decomposition in Eq.~\eqref{eq:biased_pai} to the first-order PF given in Eq.~\eqref{eq:first_pf}.

Biased TE-PAI shares some features with Exact TE-PAI but differs in its error behavior.
As in Exact TE-PAI, the expected gate count of Biased TE-PAI converges in the limit $r\to\infty$, allowing the discretization error to be eliminated (see also Appendix~\ref{sec:gate_count_gen}).
However, an approximation error due to replacing $\mathcal{R}_{P_i}(\theta_i)$ with $\mathcal{R}_{P_i}^{(\mathrm{BI})}(\theta_i)$ remains in Biased TE-PAI.
This error is bounded above by $\Delta\|\bm{c}\|_1T$ even in the limit $r\to\infty$.

We also find that a special case of Biased TE-PAI is closely related to Campbell's qDRIFT algorithm~\cite{campbell2019random}, which we call \emph{original qDRIFT}.
Specifically, we propose \emph{qDRIFT-like TE-PAI}, a special case of Biased TE-PAI obtained by setting $\Delta_r=2T\|\bm{c}\|_1/r=\|\bm{\theta}\|_1$, and show that it corresponds to original qDRIFT up to higher-order corrections in the Trotter step; see \mbox{Appendix~\ref{sec:qdrift_like_tepai}}.

It should be noted that the number of steps $r$ in original qDRIFT and the rotation angle $\Delta$ in Biased TE-PAI play analogous roles in controlling the bias.
In original qDRIFT, increasing $r$ can reduce the bias. 
In contrast, decreasing $\Delta$ in Biased TE-PAI lowers the upper bound $\Delta\|\bm{c}\|_1T$ on the magnitude of the bias.
The connection is explicit in qDRIFT-like TE-PAI, where $\Delta_r=2T\|\bm{c}\|_1/r$ and increasing the number of steps therefore amounts to decreasing the rotation angle.
In this sense, the two approaches are essentially equivalent ways to reduce the bias.

\vspace{1em}
Table~\ref{tab:comparison} summarizes the bias and sampling overhead of Exact and Biased TE-PAI in the limit $r\to\infty$.
Exact TE-PAI achieves zero bias at the cost of a larger sampling overhead, motivating an intermediate approach between the two methods.

\section{Generalized TE-PAI}\label{sec:gen_tepai}
\subsection{Definition}
We propose \emph{Generalized TE-PAI}, which interpolates between Exact and Biased TE-PAI.
Generalized TE-PAI replaces each Pauli rotation channel $\mathcal{R}_{P_i}(\theta_i)$ in the first-order PF given in Eq.~\eqref{eq:first_pf} with a linear combination of the exact channel and its biased approximation $\mathcal{R}_{P_i}^{(\mathrm{BI})}(\theta_i)$ defined in Eq.~\eqref{eq:biased_pai}:
\begin{align}
    \mathcal{S}^{(\mathrm{GEN})}(\tau) &\coloneqq \prod_{i=1}^L\mathcal{R}_{P_i}^{(\mathrm{GEN})}(\theta_i), \label{eq:gen_tepai} \\
    \mathcal{R}_{P_i}^{(\mathrm{GEN})}(\theta_i) &\coloneqq \lambda_i\mathcal{R}_{P_i}(\theta_i) + (1-\lambda_i)\mathcal{R}_{P_i}^{(\mathrm{BI})}(\theta_i) \notag\\
    =\kappa_{i,1}\mathbbm{1} &+ \kappa_{i,2}\mathcal{R}_{P_i}(\sgn(\theta_i)\Delta) + \kappa_{i,3} \mathcal{R}_{P_i}(\pi)
\end{align}
where $\lambda_i\in[0,1]$ is an interpolation parameter for each $i=1, \cdots, L$, and
\begin{equation}\label{eq:coefficients}
\begin{aligned}
    \kappa_{i,1}(\theta_i, \lambda_i, \Delta) &= \lambda_i \gamma_1(|\theta_i|) + (1-\lambda_i)\left(1-\frac{|\theta_i|}{\Delta} \right), \\
    \kappa_{i,2}(\theta_i, \lambda_i, \Delta) &= \lambda_i \gamma_2(|\theta_i|) + (1-\lambda_i)\frac{|\theta_i|}{\Delta}, \\
    \kappa_{i,3}(\theta_i, \lambda_i, \Delta) &= \lambda_i \gamma_3(|\theta_i|).
\end{aligned}
\end{equation}

Setting $\lambda_i=1$ recovers Exact TE-PAI, whereas setting $\lambda_i=0$ recovers Biased TE-PAI.
Thus, Generalized TE-PAI encompasses both methods and enables interpolation between them.

We implement an unbiased estimator for Eq.~\eqref{eq:gen_tepai} using the QPD procedure in Appendix~\ref{sec:qpd}.
Specifically, independently sample $\hat{j}_{k,i}\in\{1,2,3\}$ for every Trotter step $k=1,\ldots,r$ and Hamiltonian term $i=1,\ldots,L$ with probability
\begin{align}
    p_i^{(\mathrm{GEN})}(j)
    =\frac{|\kappa_{i,j}|}{\|\boldsymbol{\kappa}_i\|_1},
\end{align}
where $\boldsymbol{\kappa}_i=(\kappa_{i,1},\kappa_{i,2},\kappa_{i,3})$.
Let $\hat{X}$ denote the outcome obtained by measuring $O$ after applying $\prod_{k=1}^{r}\prod_{i=1}^{L}\mathcal{R}_{P_i}(\phi_{i,\hat{j}_{k,i}})$ to $\rho$, where $\phi_{i,1}=0$, $\phi_{i,2}=\operatorname{sgn}(\theta_i)\Delta$, and $\phi_{i,3}=\pi$.
The estimator of Generalized TE-PAI for a single shot is defined as
\begin{align}
    \hat{o}
    \coloneqq\left(
        \prod_{k=1}^{r}\prod_{i=1}^{L}
        \|\boldsymbol{\kappa}_i\|_1
        \operatorname{sgn}\!\left(\kappa_{i,\hat{j}_{k,i}}\right)
    \right)\hat{X}.
\end{align}
We repeat the circuit sampling and measurement independently for each of the $M$ shots and average the resulting samples of $\hat{o}$.
The expectation value of $\hat{o}$ and the corresponding sampling overhead, which will be used in the subsequent analysis, are given by
\begin{align}
    m_r \coloneqq \mathbb{E}[\hat{o}]=\operatorname{Tr}\left[O\left\{\mathcal{S}^{(\mathrm{GEN})}(\tau)\right\}^{r}[\rho]\right],
\end{align}
and
\begin{align}
    G_r^2
    \coloneqq
    \left(\prod_{i=1}^{L}\|\boldsymbol{\kappa}_i\|_1\right)^{2r},
\end{align}
respectively.

\subsection{Gate Count and Error Analysis}\label{subsec:error_analysis}
In this section, we describe two features of Generalized TE-PAI: the expected gate count and the MSE upper bound.
Note that as in the original TE-PAI~\cite{kiumi2025te}, the following discussion extends to time-dependent Hamiltonians $H(t)=\sum_i c_i(t)P_i$ with $\|\bm{c}\|_1 T$ replaced by $\int_0^T \|\bm{c}(t)\|_1\,dt$ (and, for Generalized TE-PAI, $VT$ by $\int_0^T \sum_i \lambda_i |c_i(t)|\,dt$).

First, we estimate the expected gate count of Generalized TE-PAI.
Throughout this work, we count each nonidentity Pauli rotation as one gate and assign zero cost to the identity.
We show that it converges to a finite value $\nu_{\infty}^{(\mathrm{GEN})}$ in the limit of infinitely many Trotter steps $r\to\infty$ as follows (see Appendix~\ref{sec:gate_count_gen}):
\begin{align}\label{eq:gate_count_gen}
    \nu_{\infty}^{(\mathrm{GEN})}
    =
    \frac{2\|\bm{c}\|_1T}{\Delta}
    +\frac{5}{6}VT\Delta
    +\mathcal{O}(VT\Delta^3).
\end{align}
This convergence allows us to consider the infinite-Trotter-step limit and neglect discretization errors when evaluating the bias.

Second, our analysis also yields the MSE upper bound, as shown in Proposition~\ref{prop:mse_gen}.
See Secs.~\ref{subsec:analysis_error_pai} and \ref{subsec:error_gen} for the derivation.
\begin{proposition}\label{prop:mse_gen}
    Suppose that $0<\Delta\le\pi/2$ and $\lambda_i\in[0,1]$ for $i=1,\cdots, L$.
    Set $V=\sum_{i=1}^L\lambda_i|c_i|$ and define
    \begin{align}
        G^2(V, \Delta)=\exp\!\left(4VT\tan\frac{\Delta}{2}\right), \\
        b(V, \Delta) = \Delta(\|\bm{c}\|_1-V)T. \label{eq:bias_gen}
    \end{align}
    In the limit of infinitely many Trotter steps, $r\to\infty$, and under the assumption $\|O\|\le 1$, the MSE obtained by averaging $M$ independent samples of the Generalized TE-PAI estimator satisfies
    \begin{align}\label{eq:mse_gen}
    \lim_{r\to\infty}\operatorname{MSE}_r \leq b^2(V, \Delta)+\frac{G^2(V, \Delta)}{M} \eqqcolon \varepsilon^2(V, \Delta, M).
    \end{align}
\end{proposition}
\noindent
Here, $b(V,\Delta)$ denotes an upper bound on the magnitude of the bias in the limit $r\to\infty$.
$G^2(V,\Delta)$ denotes the corresponding sampling overhead.
We refer to $V$ as the effective interpolation parameter.

The appropriate choice of the effective interpolation parameter $V$ depends on the specific setting and optimization objective.
In this paper, we determine $V$ by minimizing the total cost subject to a prescribed MSE budget.
Implementing Generalized TE-PAI requires choosing individual parameters $\{\lambda_i\}$ that realize this $V$; see Sec.~\ref{sec:cost_min} for details.

\section{Cost Minimization}\label{sec:cost_min}
The total execution cost of a quantum algorithm is often quantified as the product of the cost per circuit and the number of circuits, measurements, or shots~\cite{granet2024hamiltonian, peetz2026quantum}.
Following this convention, we quantify the total cost of Generalized TE-PAI as the product of the expected gate count per circuit in the limit $r\to\infty$ and the number $M$ of independent shots.

For an analytical treatment, we make the following assumptions.
First, although the number of shots $M$ must be a positive integer, we relax this constraint and treat $M$ as a continuous variable.
Second, we consider the regime $\|\bm{c}\|_1T\gg1$.
This condition holds when the coefficient norm $\|\bm{c}\|_1$ is sufficiently large and/or the simulation time $T$ is sufficiently long.

Under $\|\bm{c}\|_1T\gg1$, Eq.~\eqref{eq:bias_gen} shows that for a fixed nonzero $\Delta$, keeping $b(V,\Delta)$ small by adjusting $V$ requires $V\to\|\bm{c}\|_1$ as $\|\bm{c}\|_1T$ increases.
The resulting sampling overhead $G^2(V,\Delta)$ then grows exponentially with $\|\bm{c}\|_1T$.
In other words, we need to take $0<\Delta\ll1$ to suppress the MSE bound \eqref{eq:mse_gen} under $\|\bm{c}\|_1T\gg 1$.
In this \mbox{small-$\Delta$} regime, we make the following approximations:
\begin{itemize}
    \item We approximate the expected gate count per circuit by $\nu(\Delta)=2\|\bm{c}\|_1T/\Delta$, the leading term in Eq.~\eqref{eq:gate_count_gen}.
    \item Using $\tan(\Delta/2)=\Delta/2+\mathcal{O}(\Delta^3)$, we approximate the sampling overhead as $G^2(V,\Delta)\sim G_{\text{appr}}^2(V, \Delta)=e^{2VT\Delta}$, yielding the approximate MSE upper bound $\varepsilon^2_{\text{appr}}(V, \Delta, M)\coloneqq b^2(V, \Delta) + G_{\text{appr}}^2(V, \Delta)/M$.
\end{itemize}

Treating $M$ as a continuous variable, assuming $\|\bm{c}\|_1T\gg1$, and using the small-$\Delta$ approximations above, we minimize the total cost $C$ subject to a prescribed \emph{MSE budget} $\eta^2$, i.e.,
\begin{align}
    &\underset{V, \Delta, M}{\operatorname{minimize}} \; C=\nu(\Delta)M \notag \\
    &\text{s.t.}\quad
    \begin{cases}
        \varepsilon^2_{\text{appr}}(V, \Delta, M) \le \eta^2, \\
        0 \le V \le \|\bm{c}\|_1.
    \end{cases} \label{eq:cost_min_problem}
\end{align}
Solving the optimization problem~\eqref{eq:cost_min_problem} analytically yields the following results.
See Appendix~\ref{sec:sol_cost_min_problem} for details.
\begin{proposition}\label{prop:sol_cost_min_problem}
    Let $b_\mathrm{G}(\eta) = \frac{-1+\sqrt{1+4\eta^2}}{2}$ and assume that $\|O\|\le 1$.
    For the optimization problem~\eqref{eq:cost_min_problem}, the optimal effective interpolation parameter is
    \begin{align}\label{eq:optimal_inter_param}
        \frac{V^*(\eta)}{\|\bm{c}\|_1} = 
        \begin{cases}
            0, &3/4 \le \eta^2 \le 1, \\
            1-2b_\mathrm{G}(\eta), &0<\eta^2<3/4.
        \end{cases}
    \end{align}
    The optimal number of shots is
    \begin{align}\label{eq:optimal_nshots}
        M^*(\eta)=
        \begin{dcases}
            \frac{3}{2\eta^2},
            & 3/4 \le \eta^2 \le 1, \\
            \frac{\exp\!\left(1-2b_\mathrm{G}(\eta)\right)}
            {\eta^2-b_\mathrm{G}(\eta)^2},
            & 0<\eta^2<3/4.
        \end{dcases}
    \end{align}
    The optimal angle is 
    \begin{align}\label{eq:optimal_Δ}
        \Delta^*(\eta) =
        \begin{dcases}
            \frac{\eta}{\sqrt{3}\|\bm{c}\|_1 T}, & 3/4 \le \eta^2 \le 1, \\
            \frac{1}{2\|\bm{c}\|_1 T}, & 0<\eta^2<3/4.
        \end{dcases}
    \end{align}
    The minimum cost obtained using these optimal parameters is
    \begin{align}\label{eq:minimized_cost}
        C^*(\eta) =
        \begin{dcases}
            \frac{3\sqrt{3}(\|\bm{c}\|_1 T)^2}{\eta^3}\eqqcolon C_\mathrm{B}(\eta), \\
            \hfill 3/4 \le \eta^2 \le 1, \\
            \frac{4(\|\bm{c}\|_1 T)^2 \exp\!\left(1-2b_\mathrm{G}(\eta)\right)}{\eta^2-b_\mathrm{G}(\eta)^2}\eqqcolon C_\mathrm{G}(\eta), \\
            \hfill 0<\eta^2<3/4.
        \end{dcases}
    \end{align}
\end{proposition}
\noindent
Note that the optimal angles $\Delta^*(\eta)$ in Eq.~\eqref{eq:optimal_Δ} are consistent with the small-$\Delta$ approximation when $\|\bm{c}\|_1T\gg1$.
We refer to the regime $0<\eta^2<3/4$ as the \emph{strict regime}.

The analytical solution in Proposition~\ref{prop:sol_cost_min_problem} provides three intriguing insights into the cost-optimal strategy.
First, and most importantly, for $0<\eta^2<3/4$, the unique cost-minimizing ratio $V^*/\|\bm{c}\|_1=1-2b_\mathrm{G}(\eta)$ lies strictly between 0 (Biased TE-PAI) and 1 (Exact TE-PAI), as given by Eq.~\eqref{eq:optimal_inter_param}.
Generalized TE-PAI therefore achieves a lower cost than either method alone at the same MSE budget.

Note that since the total cost depends on the individual interpolation parameters $\{\lambda_i\}$ only through $V$, any choice of $\{\lambda_i\}$ satisfying this condition is optimal.
A simple choice is to set the interpolation parameters uniformly to $\lambda_i=V^*/\|\bm{c}\|_1$ for all $i$.

Second, in the high-accuracy limit, almost all of the MSE budget is allocated to the variance term of the approximate MSE bound.
Specifically, in the strict regime, substituting Eqs.~\eqref{eq:optimal_inter_param} and \eqref{eq:optimal_Δ} into Eq.~\eqref{eq:bias_gen} gives $b(V^*,\Delta^*)=b_\mathrm{G}(\eta)$.
As $\eta\to0$, we obtain
\begin{equation}\label{eq:optimal_error_allocation}
    b_\mathrm{G}(\eta)=\eta^2+\mathcal{O}(\eta^4).
\end{equation}
Thus, the squared-bias bound scales as $\mathcal{O}(\eta^4)$ and occupies a vanishing fraction of the MSE budget $\eta^2$.
Within this optimization, high accuracy is therefore achieved by allocating almost all of the error budget to this variance term, while allowing a small positive bias bound to reduce the sampling overhead.

Third, the optimal interpolation parameter approaches the value for Exact TE-PAI only in the zero-error limit.
As the MSE budget decreases, the optimal interpolation parameter approaches that of Exact TE-PAI, satisfying $\lim_{\eta\to0}V^*(\eta)/\|\bm{c}\|_1=1$, but it does not reach $V^*(\eta)/\|\bm{c}\|_1=1$ for any finite $\eta>0$.
This observation can be understood by considering a small perturbation of the interpolation parameter from $V=\|\bm{c}\|_1$ to $V=\|\bm{c}\|_1-\delta V$, where $\delta V>0$ is sufficiently small.
The resulting change in the approximate MSE upper bound is
\begin{equation}
\begin{aligned}
    & \varepsilon_{\text{appr}}^2\left(\|\bm{c}\|_1-\delta V, \Delta, M\right)-\varepsilon_{\text{appr}}^2\left(\|\bm{c}\|_1, \Delta, M\right) \\
    & \quad=(T \Delta \delta V)^2+\frac{e^{2 \|\bm{c}\|_1 T \Delta}}{M}\left(e^{-2 T \Delta \delta V}-1\right) \\
    & \quad=-\frac{2 T \Delta e^{2 \|\bm{c}\|_1 T \Delta}}{M} \delta V+\mathcal{O}\left((\delta V)^2\right),
\end{aligned}
\end{equation}
which is negative for sufficiently small $\delta V$.
Therefore, slightly decreasing $V$ from $\|\bm{c}\|_1$ reduces the approximate MSE upper bound.

\section{Numerical Experiment}\label{sec:numerical_experiment}
The state- and observable-independent MSE upper bound used in the optimization problem~\eqref{eq:cost_min_problem} may substantially overestimate the actual MSE for a fixed input state and observable.
We therefore compare the costs of the three methods at the same actual MSE to assess whether the optimized parameters yield a cost advantage.

We consider the transverse-field Ising Hamiltonian on $n=10$ spins
\begin{align}\label{eq:tfim_hamil}
    H &= \sum_{i=1}^{n-1}J_iZ_iZ_{i+1}+\sum_{i=1}^{n}h_iX_i,
\end{align}
where the coefficients $J_i$ and $h_i$ are independently sampled from the uniform distribution on $[-1, 1]$ and rescaled such that $\|\bm{c}\|_1=31.5$, with $\bm{c}=(h_1,J_1,h_2,J_2,\ldots,h_9,J_9,h_{10})$.
We choose the N\'eel state $\ket{0101010101}$ and the observable $O=X_1$, where $X_1$ denotes the Pauli $X$ operator acting on the first qubit.
We set the evolution time to $T=n$ and the number of Trotter steps to $r=10^5$.
We use a uniform interpolation parameter, $\lambda_i=V/\|\bm{c}\|_1$.

\begin{figure*}[t]
    \centering
    \includegraphics[width=0.7\textwidth]{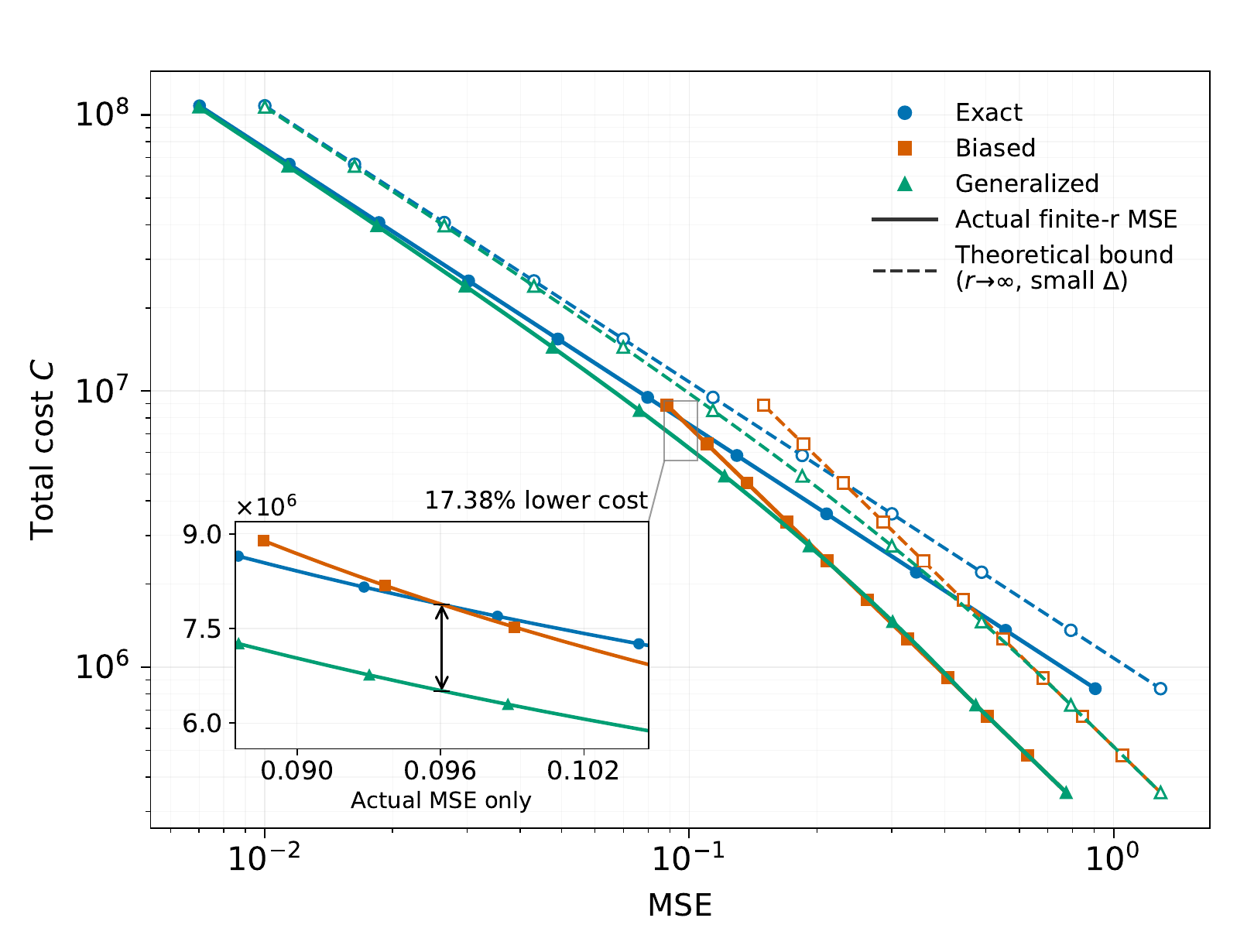}
    \caption{
    Total cost as a function of the actual MSE (solid lines) and the MSE budget (dashed lines) for the random transverse-field Ising benchmark with $n=T=10$, $\|\bm{c}\|_1=31.5$, and $r=10^5$.
    The actual MSE is evaluated deterministically using Eq.~\eqref{eq:numerical_actual_mse} for the N\'eel state $\ket{0101010101}$ and observable $O=X_1$.
    The dashed curves are obtained by solving Eq.~\eqref{eq:cost_min_problem} separately for the three methods, as described in the main text.
    The maximum cost reduction is highlighted in the inset.
    The Biased TE-PAI curves are plotted only where the optimized angle satisfies $\Delta^*\ge\max_i |\theta_i| = \max_i|2c_iT/r|$.
    }
    \label{fig:mse_comparison}
\end{figure*}

Because measurements of $O=X_1$ yield outcomes $\pm1$, the finite-$r$ MSE of the average of $M$ independent samples of $\hat{o}$ is given exactly by
\begin{align}\label{eq:numerical_actual_mse}
    \operatorname{MSE}_{r}=(m_r-o_{\mathrm{ideal}})^2+\frac{G_r^2-m_r^2}{M}.
\end{align}
We evaluate $m_r$ and the resulting MSE in Eq.~\eqref{eq:numerical_actual_mse} deterministically. Therefore, their numerical evaluation introduces no Monte Carlo error.
We use the optimal number of measurements $M=M^*$ and the optimal angle $\Delta=\Delta^*$.
Following the treatment of $M$ in Sec.~\ref{sec:cost_min}, we evaluate the MSE formula in Eq.~\eqref{eq:numerical_actual_mse} with $M$ treated as a positive real variable, without rounding to an integer.
For each of the three methods (Exact, Biased, and Generalized TE-PAI), we independently minimize the cost under the MSE constraint in Eq.~\eqref{eq:cost_min_problem}.
For Exact and Biased TE-PAI, we optimize over $(\Delta,M)$ with $V$ fixed at $\|\bm{c}\|_1$ and $0$, respectively.
For Generalized TE-PAI, we optimize over all three variables $(V,\Delta,M)$.

FIG.~\ref{fig:mse_comparison} compares the total cost as a function of the actual MSE with the corresponding cost as a function of the MSE budget.
At the same actual MSE, we compare the cost of Generalized TE-PAI with the lower cost of Exact and Biased TE-PAI.
The maximum observed cost reduction is $17.38\%$, achieved at an actual MSE of $0.0961$.

To assess the generality of this improvement, we repeat the comparison for 20 Hamiltonian instances generated with coefficient seeds $0,\ldots,19$ using the same sampling and normalization procedure.
We retain $n=T=10$, $\|\bm{c}\|_1=31.5$, and $r=10^5$.
For each Hamiltonian instance, we consider the N\'eel state $\ket{0101010101}$ and the tilted state~\cite{ares2023entanglement, joshi2024observing} $\ket{\psi_{\mathrm{tilt}}}=(\cos(\pi/8)\ket{0}+\sin(\pi/8)\ket{1})^{\otimes n}$.
We evaluate $X_1$, $X_5$, and $Z_1$ for both input states, giving 120 combinations in total.
The example in FIG.~\ref{fig:mse_comparison} corresponds to seed 3.

\begin{figure*}[t]
    \centering
    \includegraphics[width=\textwidth]{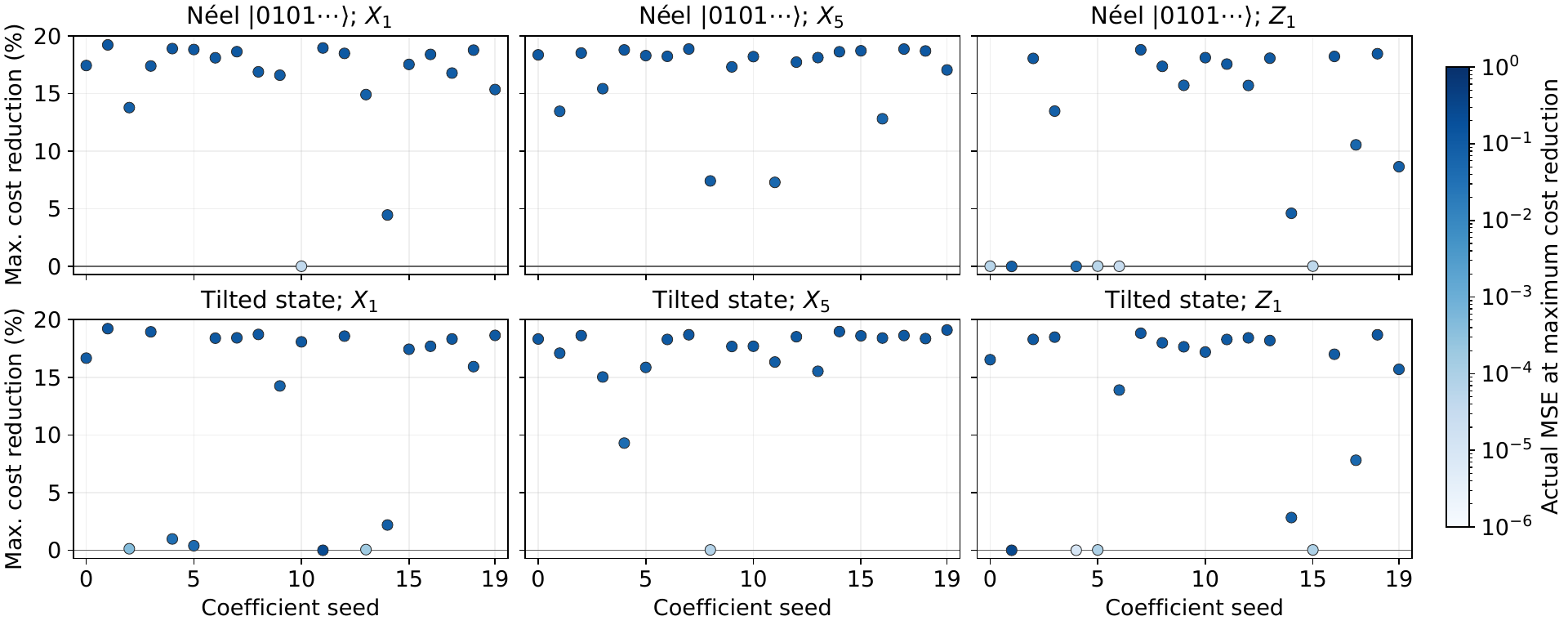}
    \caption{
    Maximum percentage cost reduction of Generalized TE-PAI relative to the cheaper of Exact and Biased TE-PAI at the same actual MSE, for 20 coefficient seeds.
    The upper and lower rows use the N\'eel state $\ket{0101010101}$ and the tilted state $\ket{\psi_{\mathrm{tilt}}}$, respectively; the columns use $X_1$, $X_5$, and $Z_1$.
    Color indicates the actual MSE at which the maximum cost reduction is achieved (logarithmic scale).
    The parameters are $n=T=10$, $\|\bm{c}\|_1=31.5$, and $r=10^5$.
    }
    \label{fig:max_reduction_seeds}
\end{figure*}

FIG.~\ref{fig:max_reduction_seeds} shows the maximum cost reduction for each combination.
For the N\'eel state $\ket{0101010101}$, the median maximum reductions over the 20 seeds are $17.47\%$, $18.20\%$, and $14.58\%$ for $X_1$, $X_5$, and $Z_1$, respectively.
For $\ket{\psi_{\mathrm{tilt}}}$, the corresponding values are $17.56\%$, $18.30\%$, and $17.09\%$.
The improvement is therefore observed across multiple Hamiltonian instances, input states, and observables, extending the evidence beyond the single example in FIG.~\ref{fig:mse_comparison}.
On the other hand, the magnitude of the improvement varies across settings.
For example, when measuring $Z_1$, six and four of the 20 seeds have maximum reductions below $1\%$ for $\ket{0101010101}$ and $\ket{\psi_{\mathrm{tilt}}}$, respectively.
Such variation can arise because the actual bias and variance depend on the Hamiltonian instance, input state, and observable, whereas the parameter choice uses an upper bound that is independent of the state and observable.

\section{Conclusion}\label{sec:conclusion}
In this study, we have proposed \emph{Generalized TE-PAI}, which encompasses the existing Exact and Biased TE-PAI methods.
Using a small-$\Delta$ approximation to the MSE upper bound, we analytically optimize the total cost of Generalized TE-PAI.
Under this approximation, an intermediate interpolation achieves a lower cost than both Exact and Biased TE-PAI for small MSE budgets.
Furthermore, numerical experiments demonstrate cost reductions across multiple Hamiltonian instances, input states, and observables.
These results suggest that the parameters obtained from the analytical optimization can also provide a cost advantage when evaluated in terms of the actual MSE.
Thus, both at the MSE upper bound and at the actual MSE, Generalized TE-PAI can reduce the total cost relative to the two prior methods that use fixed-angle interpolation of Pauli rotations for Hamiltonian simulation.
This fixed-angle structure is promising for Hamiltonian simulation on early FTQC because synthesis techniques such as Catalyst Tower can reduce the T-gate cost of repeated fixed-angle rotations~\cite{sun2025low, kiumi2025te}.
Given that Exact TE-PAI has laid the foundation for subsequent works\cite{hayata2026continuous, dai2026structure, pages2026low, murota2026unbiased}, our work further broadens the potential applications of TE-PAI methods to Hamiltonian simulation in the early FTQC era.

Directions for future work include the following:
1) Further extensions of Generalized TE-PAI.
Ref.~\cite{murota2026error} considers the trade-off between the standard product formula and its application to probabilistic error cancellation (PEC).
In this work, we do not apply such an error-mitigation method.
A promising direction is therefore to consider a further generalization that incorporates Exact TE-PAI, Biased TE-PAI, and PEC with a finite Trotter step.
2) Cost optimization based on the actual MSE.
Ref.~\cite{coyle2026problem} optimizes the probability distribution of qDRIFT with respect to a truncated approximation to the MSE for each input state and observable.
Extending this approach to quasiprobability sampling would be an interesting direction for future work.

\section{Acknowledgements}
Y.M. thanks Hayata Morisaki for a fruitful discussion at the very early stage of this project.
Y.M. was supported by JST SPRING, Grant Number JPMJSP2138.
This work is partially supported by JST ASPIRE (Grant Nos. JPMJAP2319 and JPMJAP26A4), JST COI-NEXT (Grant No. JPMJPF2014), JST Moonshot R\&D (Grant No. JPMJMS256J), MEXT Q-LEAP (Grant No. JPMXS0120319794), and JST NEXUS (Grant No. JPMJNX26C6).
K.M. was supported by JSPS KAKENHI (Grant No. 24K16980), and JST CREST (Grant No. JPMJCR24I4).
C.K. was supported by JST PRESTO Grant Number JPMJPR25F1, JSPS KAKENHI Grant Number JP26K17052, and JST ASPIRE Grant Number JPMJAP2319.

\appendix

\section{Quasiprobability Decomposition} \label{sec:qpd}
In this appendix, we review \emph{quasiprobability decomposition} (QPD)~\cite{piveteau2022quasiprobability}, which forms the basis of Generalized TE-PAI.
Let $\{ \mathcal{V}_j \}_{j=1}^K$ be a set of implementable unitary channels.

\subsection{Single Channel}
A QPD of a target quantum channel $\mathcal{E}$ is an expansion of the form
\begin{align}
  \mathcal{E} = \sum_{j=1}^K a_j \mathcal{V}_j
\end{align}
where $a_j \in \mathbb{R}, \quad \sum_j a_j = 1$.
The decomposition $\mathcal{E} = \sum_j a_j \mathcal{V}_j$ enables a stochastic simulation procedure: one samples an index $\hat j$ with probability
\begin{align}
  p_j \coloneq \frac{|a_j|}{\|\bm{a}\|_1},
\end{align}
where the $\ell_1$-norm is defined as $\|\bm{a}\|_1\coloneqq \sum_{j=1}^K |a_j|$.
The corresponding random linear map is
\begin{align}
  \hat{\mathcal{E}}\coloneqq \|\bm{a}\|_1 \, \mathrm{sgn}(a_{\hat j}) \, \mathcal{V}_{\hat j}.
\end{align}
As a result, $\hat{\mathcal{E}}$ is an unbiased estimator of $\mathcal{E}$: $\mathbb{E}[\hat{\mathcal{E}}] = \mathcal{E}$.

To estimate the expectation value of an observable $O$ after applying $\mathcal{E}$ to a state $\rho$, let $\hat X$ denote the outcome obtained by measuring $O$ after applying the sampled channel $\mathcal{V}_{\hat j}$ to $\rho$.
For a fixed sampled index $\hat j$, the conditional expectation of the measurement outcome satisfies
\begin{align}
    \mathbb{E}_{\mathrm{meas}}\left[\hat X|\hat j\right]=\operatorname{Tr}\left[O\mathcal{V}_{\hat j}(\rho)\right],
\end{align}
where $\mathbb{E}_{\mathrm{meas}}$ denotes the expectation over measurement outcomes.
The estimator for a single shot is
\begin{align}
    \hat{o}\coloneqq\|\bm{a}\|_1\operatorname{sgn}(a_{\hat j})\hat X.
\end{align}
Let $\mathbb{E}_{\mathrm{circ}}$ denote the expectation over the sampled index $\hat j$.
Then, by taking the expectation first over the measurement outcome and then over the sampled index, we obtain
\begin{equation}
\begin{aligned}
    \mathbb{E}[\hat{o}]
    &= \mathbb{E}_{\mathrm{circ}}\left[
    \mathbb{E}_{\mathrm{meas}}\left[\hat{o}|\hat j\right]
    \right] \\
    &= \mathbb{E}_{\mathrm{circ}}\left[
    \|\bm{a}\|_1\operatorname{sgn}(a_{\hat j})
    \operatorname{Tr}\left[O\mathcal{V}_{\hat j}(\rho)\right]
    \right] \\
    &= \sum_{j=1}^{K}p_j\|\bm{a}\|_1\operatorname{sgn}(a_j)
    \operatorname{Tr}\left[O\mathcal{V}_j(\rho)\right] \\
    &= \sum_{j=1}^{K}a_j\operatorname{Tr}\left[O\mathcal{V}_j(\rho)\right] \\
    &= \operatorname{Tr}\left[
    O\left(\sum_{j=1}^{K}a_j\mathcal{V}_j\right)(\rho)
    \right] \\
    &= \operatorname{Tr}\left[O\mathcal{E}(\rho)\right].
\end{aligned}
\end{equation}
Thus, $\hat{o}$ is an unbiased estimator of the expectation value $\operatorname{Tr}[O\mathcal{E}(\rho)]$.
We estimate this expectation value by averaging independent samples of $\hat{o}$, repeating both the circuit sampling and the measurement for each shot.

Since $|\hat X|\leq\|O\|$, the estimator satisfies $|\hat{o}|\leq\|\bm{a}\|_1\|O\|$.
Therefore, Hoeffding's inequality implies that the number of independent measurements required to achieve a statistical error $\varepsilon_{\mathrm{stat}}$ with failure probability at most $\delta$ scales as
\begin{align}
    \mathcal{O}\left(
    \frac{\|O\|^2\|\bm{a}\|_1^2\log(1/\delta)}
    {\varepsilon_{\mathrm{stat}}^2}
    \right).
\end{align}
Since a larger $\|\bm{a}\|_1^2$ requires more measurements, we refer to $\|\bm{a}\|_1^2$ as the \emph{sampling overhead}.

\subsection{Channel Product}\label{subsec:channel_product}
The QPD approach described above for a single channel generalizes directly to a product of channels.
Consider a product of channels $\mathcal{U} = \prod_{i=1}^N \mathcal{E}_i$, where each channel $\mathcal{E}_i$ has a quasiprobability decomposition
\begin{align}
  \mathcal{E}_i = \sum_{j=1}^{K_i}a_{i,j}\mathcal V_{i,j}.
\end{align}
Writing $\bm a^{(i)}=(a_{i,1},\ldots,a_{i,K_i})$, we independently sample $\hat j_i$ with probability
\begin{align}
  p_{i,j}=\frac{|a_{i,j}|}{\|\bm a^{(i)}\|_1}.
\end{align}
We repeat this sampling for each $i$ and define the random map
\begin{align}
  \hat{\mathcal{U}}= \left(\prod_{i=1}^N \|\bm{a}^{(i)}\|_1 \, \mathrm{sgn}(a_{i, \hat j_i})\right) \left(\prod_{i=1}^N \mathcal{V}_{i, \hat j_i}\right),
\end{align}
which satisfies $\mathbb{E}[\hat{\mathcal{U}}]=\mathcal{U}$.

As in the single-channel case, let $\hat X$ denote the outcome obtained by measuring the observable $O$ after applying the sampled channel product $\prod_{i=1}^N \mathcal{V}_{i, \hat j_i}$ to a state $\rho$.
The estimator for a single shot is
\begin{align}
    \hat o = \left(\prod_{i=1}^N \|\bm{a}^{(i)}\|_1 \, \mathrm{sgn}(a_{i, \hat j_i})\right) \hat X,
\end{align}
which satisfies $\mathbb{E}[\hat{o}]=\operatorname{Tr}[O\mathcal{U}[\rho]]$.
The overall sampling overhead is
\begin{align}\label{eq:sampling_overhead}
    \prod_{i=1}^{N}\|\bm a^{(i)}\|_1^2.
\end{align}

\section{Single-Step Comparison of qDRIFT-like TE-PAI and qDRIFT}\label{sec:qdrift_like_tepai}
We show that, for a single step, qDRIFT-like TE-PAI differs from original qDRIFT by $\mathcal{O}(r^{-2})$ in the diamond norm.
For a Hamiltonian $H$, a simulation time $T$, and $r$ Trotter steps, original qDRIFT yields the stochastic channel
\begin{align}\label{eq:qdrift}
    \mathcal{S}^{(\mathrm{qD})}\left( \tau \right) = \sum_{i=1}^L p_i^{(\mathrm{qD})} \mathcal{R}_{P_i}(\sgn(c_i)\|\bm{\theta}\|_1),
\end{align}
where $p_i^{(\mathrm{qD})}=|\theta_i|/\|\bm{\theta}\|_1=|c_i|/\|\bm{c}\|_1$.
To implement original qDRIFT, one samples $\hat{i}\in\{1,\ldots,L\}$ according to the probability distribution $p_i^{(\mathrm{qD})}$ and applies the rotation channel $\mathcal{R}_{P_{\hat{i}}}(\sgn(c_{\hat{i}})\|\bm{\theta}\|_1)$ about the rotation axis corresponding to $\hat{i}$.

We define qDRIFT-like TE-PAI by choosing the positive angle $\Delta_r=\|\bm\theta\|_1$.
The rotation associated with term $i$ then has angle $\operatorname{sgn}(c_i)\|\bm\theta\|_1$:
\begin{align}
    &\mathcal{S}^{(\mathrm{qDl})}\left( \tau \right) \coloneqq \prod_{i=1}^L \mathcal{R}^{(\mathrm{qDl})}(\theta_i),\\
    &\mathcal{R}^{(\mathrm{qDl})}(\theta_i)\coloneqq\left(1-\frac{|\theta_i|}{\|\bm{\theta}\|_1}\right)\mathbbm{1} + \frac{|\theta_i|}{\|\bm{\theta}\|_1} \mathcal{R}_{P_i}(\sgn(c_i)\|\bm{\theta}\|_1).
\end{align}
Note that the gate count of qDRIFT-like TE-PAI no longer converges to a finite value in the limit $r\to\infty$.
This follows by substituting $\Delta_r=\|\bm{\theta}\|_1$ and $V=0$ into the expected gate count in Eq.~\eqref{eq:gate_count_gen_finite_r}, which gives the expected total gate count of qDRIFT-like TE-PAI as $\nu_r^{(\mathrm{BI})}=r\sum_{i=1}^{L}\frac{|\theta_i|}{\Delta_r}=r$.

Original qDRIFT and qDRIFT-like TE-PAI use the same probabilities $p_i^{(\mathrm{qD})}=|c_i|/\|\bm c\|_1$, but employ different sampling rules.
The former makes a single choice, equivalent to rolling an $L$-sided die once, where face $i$ appears with probability $p_i^{(\mathrm{qD})}$.
The latter makes a sequence of Bernoulli choices, equivalent to performing $L$ independent coin tosses, each with probability $p_i^{(\mathrm{qD})}$ of heads.
In the latter procedure, all $L$ trials may select the identity, whereas this cannot occur in the former procedure.
This distinction gives rise to the discrepancy.

The difference between these two channels is $\mathcal{O}(r^{-2})$ in the diamond norm, as shown in the following:
\begin{proposition}\label{thm:dist_qdrift_and_qdrift_like_tepai}
    The diamond norm of the difference between original qDRIFT and qDRIFT-like TE-PAI channels satisfies
    \begin{equation}
    \begin{aligned}
        &\|\mathcal{S}^{(\mathrm{qD})}(\tau) - \mathcal{S}^{(\mathrm{qDl})}(\tau)\|_{\diamond} \\
        &\le \sum_{k=2}^L \binom{L}{k}\left(\frac{\|\bm{\theta}\|_1}{L}\right)^k \in \mathcal{O}(r^{-2}).
    \end{aligned}
    \end{equation}
\end{proposition}
\begin{proof}
    With $\mathcal{A}_i\coloneqq\mathcal{R}_{P_i}(\sgn(c_i)\|\bm{\theta}\|_1)-\mathbbm{1}$ and $p_i\coloneqq p_i^{(\mathrm{qD})}$, original qDRIFT is represented as $\mathcal{S}^{(\mathrm{qD})}(\tau)=\mathbbm{1}+\sum_i p_i\mathcal{A}_i$, whereas qDRIFT-like TE-PAI is given by
    \begin{equation}
    \begin{aligned}
        \mathcal{S}^{(\mathrm{qDl})}(\tau)&=\mathbbm{1}+\sum_{i=1}^L p_i\mathcal{A}_i \\
        &+ \sum_{k=2}^L \sum_{1\le i_1<\cdots<i_k\le L} p_{i_1}\cdots p_{i_k} \mathcal{A}_{i_k}\cdots \mathcal{A}_{i_1}.
    \end{aligned} 
    \end{equation}
    Therefore, the diamond norm of the difference between the two channels is bounded above as follows:
    \begin{equation}
    \begin{aligned}
        &\|\mathcal{S}^{(\mathrm{qDl})}(\tau)-\mathcal{S}^{(\mathrm{qD})}(\tau)\|_{\diamond} \\
        &\le \sum_{k=2}^L \sum_{1\le i_1<\cdots<i_k\le L} p_{i_1}\cdots p_{i_k} \|\mathcal{A}_{i_k}\cdots \mathcal{A}_{i_1}\|_{\diamond} \\
        &\le \sum_{k=2}^L \sum_{1\le i_1<\cdots<i_k\le L} p_{i_1}\cdots p_{i_k} \|\mathcal{A}_{i_k}\|_{\diamond}\cdots\|\mathcal{A}_{i_1}\|_{\diamond},
    \end{aligned}
    \end{equation}
    where the first inequality follows from the triangle inequality and the second from the submultiplicativity of the diamond norm.
    Moreover, using $\|\mathcal{A}_i\|_{\diamond}\le\|\bm{\theta}\|_1$, we obtain
    \begin{align}\label{eq:dist_qdrift_and_qdrift_like_tepai_1}
        \|\mathcal{S}^{(\mathrm{qDl})}(\tau)-\mathcal{S}^{(\mathrm{qD})}(\tau)\|_{\diamond}\le \sum_{k=2}^L \|\bm{\theta}\|_1^k \;e_k(p_1, \cdots, p_L),
    \end{align}
    where $e_k(p_1, \cdots, p_L)\coloneqq \sum_{1\le i_1<\cdots<i_k\le L}p_{i_1}\cdots p_{i_k}$ is the elementary symmetric polynomial of degree $k$~\cite{ben2014maclaurin}.
    We define
    \begin{align}
        E_k(p_1, \cdots, p_L)\coloneqq\frac{e_k(p_1, \cdots, p_L)}{\binom{L}{k}}.
    \end{align}
    Then, by Maclaurin's inequality~\cite{hardy1952inequalities},
    \begin{align}
        \frac{1}{L} = E_1(p_1, \cdots, p_L)\ge E_k(p_1, \cdots, p_L)^{1/k}.
    \end{align}
    We therefore obtain $e_k(p_1, \cdots, p_L)\le \tbinom{L}{k}/L^k$.
    Substituting this bound into Eq.~\eqref{eq:dist_qdrift_and_qdrift_like_tepai_1} yields the desired result.
\end{proof}

\section{Derivation of the Expected Gate Count in Eq.~(\ref{eq:gate_count_gen})}\label{sec:gate_count_gen}
We here derive the expected gate count \eqref{eq:gate_count_gen} in the limit of infinitely many Trotter steps.
Let $\nu_i$ denote the expected gate count for a single sampled rotation associated with the $i$-th Hamiltonian term.
Since $\kappa_{i,1},\kappa_{i,2}\ge0$, $\kappa_{i,3}\le0$, and $\sum_{j=1}^3\kappa_{i,j}=1$, we have
\begin{align}
    \nu_i=1-p_i^{(\mathrm{GEN})}(1)=\frac{\kappa_{i,2}-\kappa_{i,3}}
    {1-2\kappa_{i,3}}.
\end{align}
Expanding the coefficients in Eq.~\eqref{eq:coefficients} as $r\to\infty$ gives
\begin{align}
    \kappa_{i,2}
    &=
    |\theta_i|
    \left(
        \frac{1-\lambda_i}{\Delta}
        +\frac{\lambda_i}{\sin\Delta}
    \right)
    +\mathcal{O}(r^{-3}), \\
    \kappa_{i,3}
    &=
    -\frac{\lambda_i|\theta_i|}{2}\tan\frac{\Delta}{2}
    +\mathcal{O}(r^{-2}).
\end{align}
Using $1/(1+x)=1-x+\mathcal{O}(x^2)$ and $|\theta_i|=2|c_i|T/r$, we therefore obtain
\begin{align}\label{eq:each_gate_count_gen}
    \nu_i
    &=
    \frac{|c_i|T}{r}
    \left[
        \frac{2(1-\lambda_i)}{\Delta}
        +\lambda_i\frac{3-\cos\Delta}{\sin\Delta}
    \right]
    +\mathcal{O}(r^{-2}).
\end{align}

Summing over all Hamiltonian terms and Trotter steps yields
\begin{align}
    \nu_r^{(\mathrm{GEN})}
    &\coloneqq r\sum_{i=1}^L\nu_i \\
    &=
    \frac{2(\|\bm{c}\|_1-V)T}{\Delta}
    +VT\frac{3-\cos\Delta}{\sin\Delta}
    +\mathcal{O}(r^{-1}),\label{eq:gate_count_gen_finite_r}
\end{align}
where $V=\sum_{i=1}^L\lambda_i|c_i|$.
Therefore, the limiting expected gate count is
\begin{align}
    \nu_{\infty}^{(\mathrm{GEN})}
    &\coloneqq
    \lim_{r\to\infty}\nu_r^{(\mathrm{GEN})}
    \notag\\
    &=
    \frac{2(\|\bm{c}\|_1-V)T}{\Delta}
    +VT\frac{3-\cos\Delta}{\sin\Delta}.
\end{align}
Finally, using the small-$\Delta$ approximation
\begin{align}
    \frac{3-\cos\Delta}{\sin\Delta}
    =
    \frac{2}{\Delta}+\frac{5\Delta}{6}+\mathcal{O}(\Delta^3),
\end{align}
we obtain Eq.~\eqref{eq:gate_count_gen}.

\section{Proof of Proposition~\ref{prop:mse_gen}}\label{sec:mse_gen_tepai}
In this appendix, we derive the MSE bound for Generalized TE-PAI, which is given in the main text.
In Appendix~\ref{subsec:analysis_error_pai}, we bound the approximation error introduced by the Biased PAI, then use this bound in Appendix~\ref{subsec:error_gen} to bound the MSE of Generalized TE-PAI, yielding Proposition~\ref{prop:mse_gen}.

\subsection{Approximation Error of Biased PAI}\label{subsec:analysis_error_pai}
We use the diamond distance to characterize the difference between two channels:
\begin{equation}
\begin{aligned}
    d(\mathcal{U}, \mathcal{V}) &\coloneqq \frac12 \|\mathcal{U}-\mathcal{V}\|_{\diamond}, \\
    \|\mathcal{U}-\mathcal{V}\|_{\diamond} &\coloneqq \max _\rho\|(\mathcal{U} \otimes \operatorname{id})(\rho)-(\mathcal{V} \otimes \operatorname{id})(\rho)\|_1,
\end{aligned}
\end{equation}
where $\|\cdot\|_1$ denotes the trace norm.
Operationally, when two channels are applied to an arbitrary quantum state $\rho$ and an arbitrary observable $O$ with $\|O\|\le 1$ is measured, the difference in expectation values is bounded above by the diamond norm:
\begin{align}\label{eq:trace_diff_diamond_dist}
    |\Tr[O\mathcal{U}[\rho]]-\Tr[O\mathcal{V}[\rho]]| \le \|\mathcal{U}-\mathcal{V}\|_{\diamond} = 2d(\mathcal{U},\mathcal{V}).
\end{align}
Consequently, a channel-distance bound expressed in terms of $d$ must be multiplied by $2$ when it is used as an upper bound on the expectation-value bias.

We then establish the following bound on the approximation error for Biased TE-PAI:
\begin{lemma}\label{lemma:approximation_error_biased_PAI}
    Let $\mathcal{R}_{P_i}^{(\mathrm{BI})}(\theta_i)$ be the Biased PAI channel defined in Eq.~\eqref{eq:biased_pai}. This channel applies $\mathcal{R}_{P_i}(\sgn(\theta_i)\Delta)$ with probability $|\theta_i|/\Delta$ and the identity channel otherwise.
    Its approximation error satisfies
    \begin{equation}\label{eq:bias_biased_pai}
    \begin{aligned}
        \left\|\mathcal{R}_{P_i}^{(\mathrm{BI})}(\theta_i)-\mathcal{R}_{P_i}(\theta_i)\right\|_{\diamond}
        &=
        \left|1-\frac{|\theta_i|}{\Delta}+\frac{|\theta_i|}{\Delta}e^{-i\Delta}-e^{-i|\theta_i|} \right| \\
        &\le \frac12 |\theta_i|(\Delta-|\theta_i|).
    \end{aligned}
    \end{equation}
\end{lemma}

\begin{proof}
    With $\Pi_+\coloneqq(I+P_i)/2$ and $\Pi_- \coloneqq (I-P_i)/2$, the Pauli rotation unitary has the spectral decomposition
    \begin{align}
        R_{P_i}(\phi)=e^{-i\phi/2}\Pi_+ + e^{i\phi/2}\Pi_-,
    \end{align}
    for any $\phi \in [0, \Delta]$.
    The associated channel acts as $\mathcal R_{P_i}(\phi)[\rho]=R_{P_i}(\phi)\rho R_{P_i}(\phi)^\dagger.$
    Therefore, for any linear operator $A\in\mathrm{L}(\mathcal{H})$, $\mathcal{R}_{P_i}(\phi)$ acts on the blocks associated with the eigenspaces of $P_i$ as follows:
    \begin{equation}
    \begin{aligned}
        &\mathcal{R}_{P_i}(\phi)[\Pi_+ A\;\Pi_+] = \Pi_+ A\;\Pi_+, \\
        &\mathcal{R}_{P_i}(\phi)[\Pi_- A\;\Pi_-] = \Pi_- A\;\Pi_-, \\
        &\mathcal{R}_{P_i}(\phi)[\Pi_+ A\;\Pi_-] = e^{-i\phi}\Pi_+ A\;\Pi_-, \\
        &\mathcal{R}_{P_i}(\phi)[\Pi_- A\;\Pi_+] = e^{i\phi}\Pi_- A\;\Pi_+.
    \end{aligned}
    \end{equation}
    In other words, $\mathcal{R}_{P_i}(\phi)$ leaves the diagonal blocks unchanged and multiplies only the off-diagonal blocks by the phases $e^{\mp i\phi}$.
    
    Consider the case $\theta_i\ge0$. 
    Defining $\Phi_i \coloneqq \mathcal{R}_{P_i}^{(\mathrm{BI})}(\theta_i)-\mathcal{R}_{P_i}(\theta_i)$, we obtain
    \begin{align}\label{eq:off_diagonal}
        \Phi_i[A] = \omega_i\Pi_+A\;\Pi_- + \omega_i^*\Pi_-A\;\Pi_+,
    \end{align}
    where
    \begin{align}
        \omega_i \coloneqq 1-\frac{|\theta_i|}{\Delta}+\frac{|\theta_i|}{\Delta}e^{-i\Delta}-e^{-i|\theta_i|}.
    \end{align}
    It remains to evaluate the diamond norm of the map $\Phi_i$.
    Defining $\mathcal{F}[A]\coloneqq \Pi_+ A\;\Pi_- + \Pi_- A\;\Pi_+$, we obtain $\mathcal{F}[A] = (\mathbbm{1}-\operatorname{Ad}_{P_i})[A]/2$, where $\operatorname{Ad}_{P_i}[A] = P_iAP_i$.
    Therefore, $\|\mathcal{F}\|_{\diamond}\le1$.
    Writing the polar decomposition of $\omega_i$ as $\omega_i=|\omega_i|e^{-i\varphi}$, we can express $\Phi_i$ as $\Phi_i=|\omega_i|(\mathcal{R}_{P_i}(\varphi) \circ \mathcal{F})$, which implies $\|\Phi_i\|_{\diamond}\le |\omega_i|$.
    Having established this upper bound, we now derive a lower bound.
    We decompose the Hilbert space as $\mathcal{H}=\mathcal{H}_{+} \oplus \mathcal{H}_{-}$, where $\mathcal{H}_+$ and $\mathcal{H}_-$ denote the eigenspaces of $P_i$ corresponding to the eigenvalues $+1$ and $-1$, respectively.
    Choose unit vectors $\ket{u}\in\mathcal{H}_+$ and $\ket{v}\in\mathcal{H}_-$, and define $\ket{\psi}= (\ket{u}+\ket{v})/\sqrt{2}$ and $\rho=\ket{\psi}\bra{\psi}$.
    Then,
    \begin{align}
        \Phi_i[\rho]=\frac12(\omega_i\ket{u}\bra{v}+\omega_i^*\ket{v}\bra{u}).
    \end{align}
    In the basis $\{\ket{u},\ket{v}\}$, this is represented by the Hermitian matrix
    \begin{align}
        \Phi_i[\rho]=\frac{1}{2}
        \left(\begin{array}{cc}
        0 & \omega_i \\
        \omega_i^* & 0
        \end{array}\right).
    \end{align}
    Its eigenvalues are $\pm |\omega_i|/2$, and hence its trace norm is $\|\Phi_i[\rho]\|_1=|\omega_i|$.
    Therefore, by definition, $\|\Phi_i\|_{\diamond}\ge |\omega_i|$.
    Combining this lower bound with the upper bound yields $\|\Phi_i\|_{\diamond}=|\omega_i|$, which is the desired equality in Eq.~\eqref{eq:bias_biased_pai}.

    When $\theta_i<0$, the coefficient of the off-diagonal block in Eq.~\eqref{eq:off_diagonal} is $\omega_i^*$ instead of $\omega_i$, and the same result follows because their absolute values are identical.
    
    To prove the inequality in Eq.~\eqref{eq:bias_biased_pai}, set $x=|\theta_i|$ and $p=x/\Delta$.
    Taylor's theorem with an integral remainder gives
    \begin{align}
        \left|e^{-iy}-e^{-ix}+ie^{-ix}(y-x)\right|\le \frac{(y-x)^2}{2}. 
    \end{align}
    Applying this bound at $y=0$ and $y=\Delta$ and using $(1-p)(-x)+p(\Delta-x)=0$, we obtain
    \begin{equation}
    \begin{aligned}
        \left|(1-p)+pe^{-i\Delta}-e^{-ix}\right|
        &\le \frac{(1-p)x^2+p(\Delta-x)^2}{2}\\
        &=\frac{x(\Delta-x)}{2}.
    \end{aligned}
    \end{equation}
    This proves the stated upper bound.
\end{proof}

\subsection{Bias, Variance, and MSE of Generalized TE-PAI}\label{subsec:error_gen}
In this section, we prove Proposition~\ref{prop:mse_gen} by bounding the bias, variance, and MSE of Generalized TE-PAI.
\begin{proof}[Proof of Proposition~\ref{prop:mse_gen}]
    First, we estimate the sampling overhead in the limit $r\to\infty$.
    The $\ell_1$-norm of $\boldsymbol{\kappa}_i$ is given by
    \begin{align}
        \|\boldsymbol{\kappa}_i\|_1
        =1+\lambda_i|\theta_i|\tan\frac{\Delta}{2}
        +\mathcal{O}(r^{-2}).
    \end{align}
    The sampling overhead is therefore given by
    \begin{align}
        G_r^2
        =\left(
            1+\frac{2T}{r}\tan\frac{\Delta}{2}
            \sum_i\lambda_i|c_i|
            +\mathcal{O}(r^{-2})
        \right)^{2r}.
    \end{align}
    Its limiting value as $r\to\infty$ is
    \begin{align}\label{eq:limit_sampling_overhead}
        G^2(V,\Delta)
        &\coloneqq\lim_{r\to\infty}G_r^2
        =\exp\left(4VT\tan\frac{\Delta}{2}\right).
    \end{align}
    Since $\|O\|\le1$, each measurement outcome satisfies $|\hat{X}|\le1$, and hence
    \begin{align}
        \operatorname{Var}[\hat{o}]
        =G_r^2\mathbb{E}[\hat{X}^2]-m_r^2
        \le G_r^2.
    \end{align}

    Next, we bound the magnitude of the bias.
    Substituting $\mathcal{U}=\mathcal{U}(T)$ and $\mathcal{V}=\left\{\mathcal{S}^{(\mathrm{GEN})}(\tau)\right\}^r$ into Eq.~\eqref{eq:trace_diff_diamond_dist} yields
    \begin{equation}
    \begin{aligned}
        |\operatorname{Bias}[\hat{o}]|
        &=|m_r-o_{\mathrm{ideal}}|\\
        &\le2d\!\left(
            \mathcal{U}(T),
            \{\mathcal{S}^{(\mathrm{GEN})}(\tau)\}^{r}
        \right).
    \end{aligned}
    \end{equation}
    The triangle inequality and contractivity give
    \begin{align}
        &d(\mathcal{U}(\tau),\mathcal{S}^{(\mathrm{GEN})}(\tau))
        \notag\\
        &\le d(\mathcal{U}(\tau),\mathcal{S}(\tau))
        +d(\mathcal{S}(\tau),\mathcal{S}^{(\mathrm{GEN})}(\tau))
        \notag\\
        &\le d(\mathcal{U}(\tau),\mathcal{S}(\tau))
        +\sum_{i=1}^{L}
        d(\mathcal{R}_{P_i}(\theta_i),
          \mathcal{R}_{P_i}^{(\mathrm{GEN})}(\theta_i)).
        \label{eq:bias_gen_1}
    \end{align}
    The first term in Eq.~\eqref{eq:bias_gen_1} represents the discretization error, which satisfies~\cite{childs2021theory}
    \begin{align}\label{eq:trotter_error}
        d(\mathcal{U}(\tau),\mathcal{S}(\tau))
        \le\alpha_{\mathrm{comm}}\tau^2
        =\frac{\alpha}{r^2}.
    \end{align}
    Here, $\alpha_{\mathrm{comm}}:=\sum_{i,j=1}^{L}\|[c_iP_i,c_jP_j]\|$ and $\alpha:=\alpha_{\mathrm{comm}}T^2$.
    The second term in Eq.~\eqref{eq:bias_gen_1} corresponds to the approximation error, for which Lemma~\ref{lemma:approximation_error_biased_PAI} gives
    \begin{align}
        &d(\mathcal{R}_{P_i}^{(\mathrm{GEN})}(\theta_i),
           \mathcal{R}_{P_i}(\theta_i))
        =(1-\lambda_i)
        d(\mathcal{R}_{P_i}(\theta_i),
          \mathcal{R}_{P_i}^{(\mathrm{BI})}(\theta_i))
        \notag\\
        &\le\frac{1-\lambda_i}{4}
        |\theta_i|(\Delta-|\theta_i|).
        \label{eq:appr_error_gen}
    \end{align}
    Substituting Eqs.~\eqref{eq:trotter_error} and \eqref{eq:appr_error_gen} into Eq.~\eqref{eq:bias_gen_1} yields
    \begin{align}
        &d(\mathcal{U}(\tau),\mathcal{S}^{(\mathrm{GEN})}(\tau))
        \le\frac{\alpha}{r^2}
        +\sum_i\frac{1-\lambda_i}{4}
        |\theta_i|(\Delta-|\theta_i|).
    \end{align}
    Telescoping over the $r$ steps therefore yields
    \begin{align}
        |\operatorname{Bias}[\hat{o}]|
        &\le\frac{2\alpha}{r}
        +T\sum_{i=1}^{L}(1-\lambda_i)|c_i|
        (\Delta-|\theta_i|)
        =:b_r.
    \end{align}
    Consequently, the upper bound on the magnitude of the bias converges as $r\to\infty$ to
    \begin{align}\label{eq:limit_bias_upper_bound}
        b(V,\Delta)
        \coloneqq\lim_{r\to\infty}b_r
        =\Delta(\|\bm{c}\|_1-V)T.
    \end{align}

    Finally, we upper bound the MSE.
    The finite-$r$ MSE is upper bounded by
    \begin{align}
        \operatorname{MSE}_r=\operatorname{Bias}[\hat{o}]^2 +\frac{\operatorname{Var}[\hat{o}]}{M}\le b_r^2+\frac{G_r^2}{M}.
    \end{align}
    Therefore, combining Eqs.~\eqref{eq:limit_sampling_overhead} and \eqref{eq:limit_bias_upper_bound}, we upper bound the MSE in the limit $r\to\infty$ as
    \begin{align}
        \lim_{r\to\infty}\operatorname{MSE}_r
        \le b^2(V,\Delta)+\frac{G^2(V,\Delta)}{M}
        =:\varepsilon^2(V,\Delta,M).
    \end{align}
\end{proof}

\section{Proof of Proposition~\ref{prop:sol_cost_min_problem}}\label{sec:sol_cost_min_problem}
We prove Proposition~\ref{prop:sol_cost_min_problem} by solving the optimization problem in Eq.~\eqref{eq:cost_min_problem} using the small-$\Delta$ approximation introduced in Sec.~\ref{sec:cost_min}.
Throughout this appendix, let $a\coloneqq\|\bm{c}\|_1T>0$ and $0<\eta\le1$.
We also assume $a\gg1$.
As in the main text, we treat the number of shots $M$ as a positive real variable.
We restate the optimization problem
\begin{align}\label{eq:appx_cost_min_problem}
    &\underset{V, \Delta, M}{\operatorname{minimize}} \; C=\nu(\Delta)M \notag \\
    &\text{s.t.}\quad
    \begin{cases}
        \varepsilon^2_{\text{appr}}(V, \Delta, M) \le \eta^2, \\
        0 \le V \le \|\bm{c}\|_1, \\
        \Delta >0, \quad M>0.
    \end{cases}
\end{align}
Here, we use the quantities defined in the main text,
\begin{equation}
\begin{aligned}
    \varepsilon_{\text{appr}}^2(V,\Delta,M)
    &=b^2(V,\Delta)+\frac{G_{\text{appr}}^2(V,\Delta)}{M},\\
    G_{\text{appr}}^2(V,\Delta)&=e^{2VT\Delta},\qquad
    \nu(\Delta)=\frac{2a}{\Delta},
\end{aligned}
\end{equation}
with
\begin{align}\label{eq:bias_gen_appx}
    b(V,\Delta)=\Delta(\|\bm{c}\|_1-V)T.
\end{align}
In particular, $b(V,\Delta)$ is an upper bound on the magnitude of the bias, $G_{\text{appr}}^2(V,\Delta)$ approximates the sampling overhead, and $\nu(\Delta)$ is the leading small-$\Delta$ approximation to the expected gate count per circuit.

For fixed $V$ and $\Delta$, the cost $C$ increases with $M$.
A finite number of shots is feasible only if $b(V,\Delta)<\eta$, in which case the minimum feasible number of shots satisfies the constraint with equality:
\begin{align}
    M_{\min}(V,\Delta;\eta)
    =\frac{G_{\text{appr}}^2(V,\Delta)}
    {\eta^2-b^2(V,\Delta)}.
\end{align}

For each fixed $\Delta>0$, Eq.~\eqref{eq:bias_gen_appx} defines a one-to-one correspondence between $V$ and $b$.
We therefore use $b=b(V,\Delta)$ as a new optimization variable.
The constraints become
\begin{align}
    \Delta>0,\qquad 0\le b\le a\Delta,\qquad b<\eta.
\end{align}
Thus, $b$ and $\Delta$ are optimization variables coupled by $b\le a\Delta$; $b$ is not a prescribed function of $\Delta$.
Substituting $M_{\min}$ into the cost and using $VT\Delta=a\Delta-b$ gives the reduced objective
\begin{align}
    \widetilde C(b,\Delta;\eta)
    \coloneqq
    \frac{2a\exp(2a\Delta-2b)}{\Delta(\eta^2-b^2)}.
\end{align}
Since the logarithm is strictly increasing, minimizing this objective is equivalent to minimizing
\begin{equation}
\begin{aligned}
    \log\widetilde C(b,\Delta;\eta)
    &=\log(2a)+A(\Delta)+B(b;\eta),\\
    A(\Delta)&\coloneqq2a\Delta-\log\Delta,\\
    B(b;\eta)&\coloneqq-2b-\log(\eta^2-b^2).
\end{aligned}
\end{equation}

Temporarily omitting the coupling constraint $b\le a\Delta$, we minimize $A$ and $B$ separately over $\Delta>0$ and $0\le b<\eta$.
Their derivatives satisfy
\begin{equation}
\begin{aligned}
    A'(\Delta)=2a-\frac1\Delta,\qquad
    A''(\Delta)=\frac1{\Delta^2}>0,\\
    \partial_b B(b;\eta)=-2+\frac{2b}{\eta^2-b^2},\\
    \partial_b^2 B(b;\eta)
    =\frac{2(\eta^2+b^2)}{(\eta^2-b^2)^2}>0.
\end{aligned}
\end{equation}
Both functions are strictly convex, and their unique minimizers are
\begin{align}\label{eq:optimal_bias_and_Δ}
    \Delta_\mathrm{G}=\frac1{2a},\qquad
    b_\mathrm{G}(\eta)=\frac{-1+\sqrt{1+4\eta^2}}2.
\end{align}
Here, $b_\mathrm{G}(\eta)$ is the same quantity defined in the main text and satisfies $\eta^2=b_\mathrm{G}(\eta)^2+b_\mathrm{G}(\eta)$, so that $0<b_\mathrm{G}(\eta)<\eta$.

For a fixed $\Delta$, imposing the coupling constraint $b\le a\Delta$ gives the conditional minimizer
\begin{align}\label{eq:optimal_bias}
    b_{\mathrm{opt}}(\Delta;\eta)
    =\min\{b_\mathrm{G}(\eta),a\Delta\}.
\end{align}
The pair $(b_\mathrm{G}(\eta),\Delta_\mathrm{G})$ is feasible if and only if
\begin{align}
    b_\mathrm{G}(\eta)\le a\Delta_\mathrm{G}=\frac12
    \quad\Longleftrightarrow\quad
    \eta^2\le\frac34.
\end{align}
This condition yields the two regimes stated in the main text.

\medskip
\noindent\textit{Loose regime: $3/4\le\eta^2\le1$.}
For $\eta^2>3/4$, we have $b_\mathrm{G}(\eta)>1/2$ and hence $b_\mathrm{G}(\eta)/a>\Delta_\mathrm{G}$.
After minimizing over $b$, any point not on the boundary $b=a\Delta$ satisfies $b=b_\mathrm{G}(\eta)$ and $\Delta>b_\mathrm{G}(\eta)/a$.
On the interval $\Delta>b_\mathrm{G}(\eta)/a$, $A(\Delta)$ is increasing, so decreasing $\Delta$ toward $b_\mathrm{G}(\eta)/a$ reduces the cost.
Therefore, the global minimum is attained on the boundary $b=a\Delta$, which corresponds to $V=0$.
At $\eta^2=3/4$, the pair $(b_\mathrm{G}(\eta),\Delta_\mathrm{G})$ lies on the same boundary $b=a\Delta$.

Denote the cost restricted to this boundary by
\begin{align}
    C_\mathrm{bd}(\Delta,\eta)
    &\coloneqq\widetilde C(a\Delta,\Delta;\eta)\\
    &=\frac{2a}{\Delta(\eta^2-a^2\Delta^2)},
    \qquad 0<\Delta<\frac{\eta}{a}.
\end{align}
This function of $\Delta$ is distinct from the optimized cost $C_\mathrm{B}(\eta)$ in the main text.
Minimizing it is equivalent to maximizing $\Delta(\eta^2-a^2\Delta^2)$, whose derivative is $\eta^2-3a^2\Delta^2$.
Thus, the unique minimizing angle is $\Delta^*(\eta)=\eta/(\sqrt3\,a)$, and the corresponding bias bound is $\eta/\sqrt3$.
In this regime, $\eta/\sqrt3\le b_\mathrm{G}(\eta)$, consistent with Eq.~\eqref{eq:optimal_bias}.
The optimal parameters and minimum cost are therefore
\begin{equation}
\begin{aligned}
    V^*(\eta)&=0,\qquad
    \Delta^*(\eta)=\frac{\eta}{\sqrt3\,a},\\
    M^*(\eta)&=\frac{3}{2\eta^2},\\
    \nu(\Delta^*(\eta))&=\frac{2\sqrt3\,a^2}{\eta},\\
    C^*(\eta)&=\frac{3\sqrt3\,a^2}{\eta^3}
    =C_\mathrm{B}(\eta).
\end{aligned}
\end{equation}

\medskip
\noindent\textit{Strict regime: $0<\eta^2<3/4$.}
In this regime, the pair $(b_\mathrm{G}(\eta),\Delta_\mathrm{G})$ satisfies the coupling constraint and therefore minimizes the constrained objective.
Solving Eq.~\eqref{eq:bias_gen_appx} for $V$ gives
\begin{align}\label{eq:V_by_b}
    V(b,\Delta)=\|\bm{c}\|_1-\frac{b}{\Delta T}.
\end{align}
Substituting Eq.~\eqref{eq:optimal_bias_and_Δ} yields
\begin{align}
    \Delta^*(\eta)=\frac1{2a}, \quad V^*(\eta)=\|\bm{c}\|_1\{1-2b_\mathrm{G}(\eta)\}.
\end{align}
Since $2V^*(\eta)T\Delta^*(\eta)=1-2b_\mathrm{G}(\eta)$, the corresponding number of shots, approximation to the gate count, and minimum cost are
\begin{equation}
\begin{aligned}
    M^*(\eta)
    &=\frac{\exp\{1-2b_\mathrm{G}(\eta)\}}
    {\eta^2-b_\mathrm{G}(\eta)^2},\\
    \nu(\Delta^*(\eta))&=4a^2,\\
    C^*(\eta)
    &=\frac{4a^2\exp\{1-2b_\mathrm{G}(\eta)\}}
    {\eta^2-b_\mathrm{G}(\eta)^2}
    =C_\mathrm{G}(\eta).
\end{aligned}
\end{equation}
Restoring $a=\|\bm{c}\|_1T$ gives Proposition~\ref{prop:sol_cost_min_problem}.
The assumption $a\gg1$ ensures that the resulting angle $\Delta^*(\eta)$ is small in both regimes.

\bibliography{ref}

@article{feynman1982simulating,
  title={Simulating physics with computers},
  author={Feynman, Richard P},
  journal={International Journal of Theoretical Physics},
  volume={21},
  number={6},
  pages={467--488},
  year={1982},
  doi={10.1007/BF02650179}
}

@article{lloyd1996universal,
  title={Universal quantum simulators},
  author={Lloyd, Seth},
  journal={Science},
  volume={273},
  number={5278},
  pages={1073--1078},
  year={1996},
  publisher={American Association for the Advancement of Science}
}

@article{childs2018toward,
  title={Toward the first quantum simulation with quantum speedup},
  author={Childs, Andrew M and Maslov, Dmitri and Nam, Yunseong and Ross, Neil J and Su, Yuan},
  journal={Proceedings of the National Academy of Sciences},
  volume={115},
  number={38},
  pages={9456--9461},
  year={2018},
  publisher={National Academy of Sciences}
}

@article{childs2019faster,
  title={Faster quantum simulation by randomization},
  author={Childs, Andrew M and Ostrander, Aaron and Su, Yuan},
  journal={Quantum},
  volume={3},
  pages={182},
  year={2019},
  publisher={Verein zur F{\"o}rderung des Open Access Publizierens in den Quantenwissenschaften}
}

@article{su2021fault,
  title={Fault-tolerant quantum simulations of chemistry in first quantization},
  author={Su, Yuan and Berry, Dominic W and Wiebe, Nathan and Rubin, Nicholas and Babbush, Ryan},
  journal={PRX Quantum},
  volume={2},
  number={4},
  pages={040332},
  year={2021},
  publisher={APS}
}

@article{mcardle2020quantum,
  title={Quantum computational chemistry},
  author={McArdle, Sam and Endo, Suguru and Aspuru-Guzik, Al{\'a}n and Benjamin, Simon C and Yuan, Xiao},
  journal={Reviews of Modern Physics},
  volume={92},
  number={1},
  pages={015003},
  year={2020},
  publisher={APS}
}

@article{cao2019quantum,
  title={Quantum chemistry in the age of quantum computing},
  author={Cao, Yudong and Romero, Jonathan and Olson, Jonathan P and Degroote, Matthias and Johnson, Peter D and Kieferov{\'a}, M{\'a}ria and Kivlichan, Ian D and Menke, Tim and Peropadre, Borja and Sawaya, Nicolas PD and others},
  journal={Chemical reviews},
  volume={119},
  number={19},
  pages={10856--10915},
  year={2019},
  publisher={ACS Publications}
}

@article{hofstetter2018quantum,
  title={Quantum simulation of strongly correlated condensed matter systems},
  author={Hofstetter, Walter and Qin, Tao},
  journal={Journal of Physics B: Atomic, Molecular and Optical Physics},
  volume={51},
  number={8},
  pages={082001},
  year={2018},
  publisher={IOP Publishing}
}

@article{jordan2012quantum,
  title={Quantum algorithms for quantum field theories},
  author={Jordan, Stephen P and Lee, Keith SM and Preskill, John},
  journal={Science},
  volume={336},
  number={6085},
  pages={1130--1133},
  year={2012},
  publisher={American Association for the Advancement of Science}
}

@article{shaw2020quantum,
  title={Quantum algorithms for simulating the lattice Schwinger model},
  author={Shaw, Alexander F and Lougovski, Pavel and Stryker, Jesse R and Wiebe, Nathan},
  journal={Quantum},
  volume={4},
  pages={306},
  year={2020},
  publisher={Verein zur F{\"o}rderung des Open Access Publizierens in den Quantenwissenschaften}
}

@article{berry2015simulating,
  title={Simulating Hamiltonian dynamics with a truncated Taylor series},
  author={Berry, Dominic W and Childs, Andrew M and Cleve, Richard and Kothari, Robin and Somma, Rolando D},
  journal={Physical review letters},
  volume={114},
  number={9},
  pages={090502},
  year={2015},
  publisher={APS}
}

@article{low2019hamiltonian,
  title={Hamiltonian simulation by qubitization},
  author={Low, Guang Hao and Chuang, Isaac L},
  journal={Quantum},
  volume={3},
  pages={163},
  year={2019},
  publisher={Verein zur F{\"o}rderung des Open Access Publizierens in den Quantenwissenschaften}
}

@article{low2017optimal,
  title={Optimal Hamiltonian simulation by quantum signal processing},
  author={Low, Guang Hao and Chuang, Isaac L},
  journal={Physical review letters},
  volume={118},
  number={1},
  pages={010501},
  year={2017},
  publisher={APS}
}

@article{childs2019nearly,
  title={Nearly optimal lattice simulation by product formulas},
  author={Childs, Andrew M and Su, Yuan},
  journal={Physical review letters},
  volume={123},
  number={5},
  pages={050503},
  year={2019},
  publisher={APS}
}

@article{campbell2019random,
  title={Random compiler for fast Hamiltonian simulation},
  author={Campbell, Earl T},
  journal={Physical Review Letters},
  volume={123},
  number={7},
  pages={070503},
  year={2019},
  publisher={American Physical Society}
}

@article{berry2020time,
  title={Time-dependent Hamiltonian simulation with $L^{1}$-norm scaling},
  author={Berry, Dominic W and Childs, Andrew M and Su, Yuan and Wang, Xin and Wiebe, Nathan},
  journal={Quantum},
  volume={4},
  pages={254},
  year={2020},
  publisher={Verein zur F{\"o}rderung des Open Access Publizierens in den Quantenwissenschaften}
}

@article{cao2025unifying,
  title={Unifying framework for quantum simulation algorithms for time-dependent Hamiltonian dynamics},
  author={Cao, Yu and Jin, Shi and Liu, Nana},
  journal={Physical Review Research},
  volume={7},
  number={4},
  pages={043186},
  year={2025},
  publisher={APS}
}

@article{koczor2024probabilistic,
  title={Probabilistic interpolation of quantum rotation angles},
  author={Koczor, B{\'a}lint and Morton, John JL and Benjamin, Simon C},
  journal={Physical Review Letters},
  volume={132},
  number={13},
  pages={130602},
  year={2024},
  publisher={APS}
}

@article{kiumi2025te,
  title={TE-PAI: exact time evolution by sampling random circuits},
  author={Kiumi, Chusei and Koczor, B{\'a}lint},
  journal={Quantum Science and Technology},
  volume={10},
  number={4},
  pages={045071},
  year={2025},
  publisher={IOP Publishing}
}

@article{granet2024hamiltonian,
  title={Hamiltonian dynamics on digital quantum computers without discretization error},
  author={Granet, Etienne and Dreyer, Henrik},
  journal={npj Quantum Information},
  volume={10},
  number={1},
  pages={82},
  year={2024},
  publisher={Nature Publishing Group UK London}
}

@article{piveteau2022quasiprobability,
  title={Quasiprobability decompositions with reduced sampling overhead},
  author={Piveteau, Christophe and Sutter, David and Woerner, Stefan},
  journal={npj Quantum Information},
  volume={8},
  number={1},
  pages={12},
  year={2022},
  publisher={Nature Publishing Group UK London}
}

@article{koczor2024sparse,
  title={Sparse probabilistic synthesis of quantum operations},
  author={Koczor, B{\'a}lint},
  journal={PRX quantum},
  volume={5},
  number={4},
  pages={040352},
  year={2024},
  publisher={APS}
}

@article{kiss2023importance,
  title={Importance sampling for stochastic quantum simulations},
  author={Kiss, Oriel and Grossi, Michele and Roggero, Alessandro},
  journal={Quantum},
  volume={7},
  pages={977},
  year={2023},
  publisher={Verein zur F{\"o}rderung des Open Access Publizierens in den Quantenwissenschaften}
}

@article{chen2021concentration,
  title={Concentration for random product formulas},
  author={Chen, Chi-Fang and Huang, Hsin-Yuan and Kueng, Richard and Tropp, Joel A},
  journal={PRX Quantum},
  volume={2},
  number={4},
  pages={040305},
  year={2021},
  publisher={APS}
}

@article{childs2021theory,
  title={Theory of trotter error with commutator scaling},
  author={Childs, Andrew M and Su, Yuan and Tran, Minh C and Wiebe, Nathan and Zhu, Shuchen},
  journal={Physical Review X},
  volume={11},
  number={1},
  pages={011020},
  year={2021},
  publisher={APS}
}

@article{hasselgren2026quantum,
  title={Quantum-inspired classical simulation through randomized time evolution},
  author={Hasselgren, Fredrik and Koczor, B{\'a}lint},
  journal={arXiv preprint arXiv:2604.13144},
  year={2026}
}

@article{dai2026structure,
  title={Structure-Aware Variance Reduction for Unbiased Randomized Hamiltonian Simulation},
  author={Dai, Joshua W. and Hasselgren, Fredrik and Kiumi, Chusei},
  journal={arXiv preprint arXiv:2606.23544},
  year={2026}
}

@article{mohammadipour2026mlmc,
  title={{MLMC-qDRIFT}: Multilevel Variance Reduction for Randomized Quantum Hamiltonian Simulation},
  author={Mohammadipour, Pegah and Li, Xiantao},
  journal={arXiv preprint arXiv:2604.26865},
  year={2026}
}

@article{hayata2026continuous,
  title={Continuous-time evolution via probabilistic angle interpolation and its applications},
  author={Hayata, Tomoya and Kikuchi, Yuta},
  journal={arXiv preprint arXiv:2604.02854},
  year={2026}
}

@article{murota2026error,
  title={Error-Mitigated Hamiltonian Simulation: Complexity Analysis and Optimization for Near-Term and Early-Fault-Tolerant Quantum Computers},
  author={Murota, Keisuke and Todo, Synge and Endo, Suguru},
  journal={arXiv preprint arXiv:2603.11527},
  year={2026}
}

@book{hardy1952inequalities,
  title={Inequalities},
  author={Hardy, Godfrey Harold and Littlewood, John Edensor and P{\'o}lya, George},
  year={1952},
  publisher={Cambridge university press}
}

@article{ben2014maclaurin,
  title={Maclaurin's Inequality and a Generalized Bernoulli Inequality},
  author={Ben-Ari, Iddo and Conrad, Keith},
  journal={Mathematics Magazine},
  volume={87},
  number={1},
  pages={14--24},
  year={2014},
  publisher={Taylor \& Francis}
}

@article{pages2026low,
  title={Low-resource quantum energy gap estimation via randomization},
  author={Pages, Hugo and Kiumi, Chusei and Morohoshi, Yuto and Koczor, B{\'a}lint and Mitarai, Kosuke},
  journal={Phys. Rev. Res.},
  year={2026},
  month={Oct},
  publisher={American Physical Society},
  doi={10.1103/mxgl-96mv},
  url={https://link.aps.org/doi/10.1103/mxgl-96mv}
}

@article{sun2025low,
  title={Low-depth phase oracle using a parallel piecewise circuit},
  author={Sun, Zhu and Boyd, Gregory and Cai, Zhenyu and Jnane, Hamza and Koczor, Balint and Meister, Richard and Minko, Romy and Pring, Benjamin and Benjamin, Simon C and Stamatopoulos, Nikitas},
  journal={Physical Review A},
  volume={111},
  number={6},
  pages={062420},
  year={2025},
  publisher={APS}
}

@article{peetz2026quantum,
  title={Quantum simulation via stochastic combination of unitaries},
  author={Peetz, Joseph and Smart, Scott E and Narang, Prineha},
  journal={npj Quantum Information},
  volume={12},
  number={1},
  pages={52},
  year={2026},
  publisher={Nature Publishing Group UK London}
}

@article{yoshioka2024hunting,
  title={Hunting for quantum-classical crossover in condensed matter problems},
  author={Yoshioka, Nobuyuki and Okubo, Tsuyoshi and Suzuki, Yasunari and Koizumi, Yuki and Mizukami, Wataru},
  journal={npj Quantum Information},
  volume={10},
  number={1},
  pages={45},
  year={2024},
  publisher={Nature Publishing Group UK London}
}

@article{coyle2026problem,
  title={Problem-aware sampling for bias and variance reduction in randomised Hamiltonian simulation},
  author={Coyle, Brian and Fetherolf, Jonathan H and Romero, Antonio M{\'a}rquez and Scali, Stefano and Buonaiuto, Giuseppe and Kirsopp, Josh},
  journal={arXiv preprint arXiv:2610.31515},
  year={2026}
}

@article{ares2023entanglement,
  title={Entanglement asymmetry as a probe of symmetry breaking},
  author={Ares, Filiberto and Murciano, Sara and Calabrese, Pasquale},
  journal={Nature Communications},
  volume={14},
  pages={2036},
  year={2023},
  doi={10.1038/s41467-023-37747-8}
}

@article{joshi2024observing,
  title={Observing the quantum {Mpemba} effect in quantum simulations},
  author={Joshi, Lata Kh. and Franke, Johannes and Rath, Aniket and Ares, Filiberto and Murciano, Sara and Kranzl, Florian and Blatt, Rainer and Zoller, Peter and Vermersch, Beno{\^i}t and Calabrese, Pasquale and Roos, Christian F. and Joshi, Manoj K.},
  journal={Physical Review Letters},
  volume={133},
  pages={010402},
  year={2024},
  doi={10.1103/PhysRevLett.133.010402}
}

@article{murota2026unbiased,
  title={Unbiased Hamiltonian Simulation by Reversing Trotter Error Dynamics},
  author={Murota, Keisuke and Kikuchi, Yuta and Rinaldi, Enrico and Sauvage, Fr{\'e}d{\'e}ric and Todo, Synge},
  journal={arXiv preprint arXiv:2606.29741},
  year={2026}
}

\end{document}